\documentclass[twocolumn,twocolappendix]{aastex701}

\usepackage{amsmath}
\usepackage{newfloat}
\DeclareFloatingEnvironment[name=Algorithm,placement=t]{algorithm}
\usepackage[noend]{algpseudocode}

\algrenewcommand\algorithmicrequire{\textbf{Input:}}
\algrenewcommand\algorithmicensure{\textbf{Output:}}
\algrenewcommand\alglinenumber[1]{\scriptsize #1}
\makeatletter\renewcommand{\ALG@beginalgorithmic}{\small}\makeatother

\newcommand{\thc}{\theta_{\rm c}}
\newcommand{\thsyn}{\theta_{\rm syn}}
\newcommand{\Rreal}{R_{\rm real}}
\newcommand{\Rsyn}{R_{\rm syn}}
\newcommand{\sreal}{\sigma_{\rm real}}
\newcommand{\sgn}{\operatorname{sgn}}
\newcommand{\med}{\operatorname{med}}
\newcommand{\Ncohort}{69,295}
\newcommand{\Nprior}{63,458}
\newcommand{\Npoints}{1.09}

\newcommand{\AliasEW}{73.9}
\newcommand{\AliasEA}{29.8}

\newcommand{\Ncurves}{165,000}

\newcommand{\PerClass}{15,000}
\newcommand{\MinTheta}{1.003}

\newcommand{\MinRec}{0.914}
\newcommand{\MedTheta}{1.103}

\newcommand{\CalTheta}{1.026}
\newcommand{\CalScat}{1.055}

\newcommand{\ErasePACE}{0.3}
\newcommand{\NdipInj}{6,203}
\newcommand{\GCASshort}{39}
\newcommand{\GCASpten}{0.055}
\newcommand{\MinScat}{1.020}

\newcommand{\OOSremoved}{0.03}
\newcommand{\Nlowsnr}{55}
\newcommand{\Npartial}{3,951}

\newcommand{\NtmplLongP}{925}
\newcommand{\NharmCut}{445}
\newcommand{\Noverlap}{16}
\newcommand{\NpoolLongP}{793}
\newcommand{\NtmplCls}{64,812}

\newcommand{\NladPer}{150}
\newcommand{\SigRatioMed}{1.9}
\newcommand{\SigRatioLo}{1.2}
\newcommand{\SigRatioHi}{9.9}
\newcommand{\GPwinEA}{67}
\newcommand{\GPwinRRab}{69}
\newcommand{\GPtwoxEA}{16}
\newcommand{\FsixteenCeilEA}{76}
\newcommand{\EAladder}{11}
\newcommand{\ROTladder}{7}
\newcommand{\PickBlockSixteen}{34}
\newcommand{\PickInterSixteen}{64}
\newcommand{\PickBICSixteen}{53}
\newcommand{\PickBICrealSixteen}{39}
\newcommand{\GPshare}{35.7}
\newcommand{\GPshareEA}{68}
\newcommand{\GPshareRRab}{65}
\newcommand{\GPshareROT}{25}
\newcommand{\BinnedShare}{0.5}

\newcommand{\DSCTspread}{0.001}
\newcommand{\EAspread}{29.9}

\newcommand{\GPlenLo}{57}
\newcommand{\GPlenHi}{11,533}
\newcommand{\GPlenN}{65,286}
\newcommand{\PoolKeep}{46}
\newcommand{\PoolKeepDsct}{6.7}
\newcommand{\PoolKeepEA}{93}

\newcommand{\PoolSinDsct}{99.9}
\newcommand{\PoolSinDsctWarp}{99.2}
\newcommand{\PoolSinGap}{0.8}

\newcommand{\PoolDropDepth}{0.8}
\newcommand{\PoolDropChi}{1.0}

\newcommand{\CatN}{72,505}
\newcommand{\CatUV}{477}

\newcommand{\BankNonUV}{68,818}
\newcommand{\NoLC}{3,210}

\newcommand{\SectorLo}{1}
\newcommand{\SectorHi}{100}

\newcommand{\TrNreal}{1,413}

\newcommand{\TrCalHit}{73}
\newcommand{\TrNaiveHit}{61}

\newcommand{\TrNtrain}{66,000}

\newcommand{\TrSame}{42}
\newcommand{\TrNdiff}{826}
\newcommand{\TrPairWin}{60}
\newcommand{\TrPairLo}{57}
\newcommand{\TrPairHi}{63}
\newcommand{\TrThCal}{0.636}
\newcommand{\TrThNaive}{0.687}

\newcommand{\CellsLo}{220}
\newcommand{\CellsHi}{599}
\newcommand{\CellsMed}{254}
\newcommand{\GridOne}{17,820}
\newcommand{\GridTwo}{71,280}
\newcommand{\BeatDsct}{0.35}
\newcommand{\BeatHads}{0.00}
\newcommand{\BeatIqrZero}{0.69}
\newcommand{\BeatIqrBest}{1.25}

\newcommand{\GCASs}{0.68}
\newcommand{\GCASR}{0.88}
\newcommand{\GCASbar}{0.79}
\newcommand{\FrontS}{0.53}
\newcommand{\FrontR}{0.71}

\newcommand{\NredCls}{four}

\newcommand{\TauLagOne}{0.98}
\newcommand{\AgreeTheta}{2.3}

\newcommand{\AgreeRec}{1.2}
\newcommand{\AgreeCross}{no}

\newcommand{\SEcalLo}{0.9}
\newcommand{\SEcalHi}{3.0}
\newcommand{\SEconfLo}{0.4}
\newcommand{\SEconfHi}{1.2}

\newcommand{\HzeroCeph}{13}
\newcommand{\HzeroHADS}{19}
\newcommand{\EnvEta}{0.45}
\newcommand{\EnvNegFrac}{10.6}

\newcommand{\PmargShare}{84}

\newcommand{\PmargLongP}{8}
\newcommand{\PmargShortP}{0.3}
\newcommand{\PmargLong}{0.43}
\newcommand{\PmargShort}{3.8}

\newcommand{\EnvEAReal}{3.93}
\newcommand{\EnvEAGain}{17.37}
\newcommand{\EnvEAAdd}{0.94}
\newcommand{\EnvEBReal}{0.72}
\newcommand{\EnvEBGain}{7.37}
\newcommand{\EnvEBAdd}{-0.44}
\newcommand{\EnvEWReal}{0.43}
\newcommand{\EnvEWGain}{2.87}
\newcommand{\EnvEWAdd}{-0.89}

\newcommand{\AmpEWabove}{13.2}
\newcommand{\AmpEWclip}{1.17}
\newcommand{\AmpEWmax}{5}
\newcommand{\AmpEWrealmax}{1.81}

\newcommand{\RulerHi}{3}
\newcommand{\RulerCls}{rotators}
\newcommand{\BandBudget}{0.039}
\newcommand{\BandEmptyCls}{EA, contact binaries and $\gamma$\,Cas}
\newcommand{\BandEmptyVals}{0.075, 0.066 and 0.054}
\newcommand{\PenaltyBinds}{no}
\newcommand{\CephSumTheta}{1.78}
\newcommand{\CephSumScat}{1.15}
\newcommand{\CephSumRec}{0.88}
\newcommand{\CephAdTheta}{1.16}
\newcommand{\CephAdRec}{0.98}
\newcommand{\UnifYSO}{0.07}
\newcommand{\UnifGCAS}{2.07}
\newcommand{\UnifNtheta}{three}
\newcommand{\UnifNscat}{four}
\newcommand{\UnifGCAStheta}{1.50}
\newcommand{\UnifYSOquiet}{14}
\newcommand{\RRabKurt}{12.2}
\newcommand{\RRabSdmad}{1.90}
\newcommand{\RRabRealKurt}{2.2}
\newcommand{\RRabRealSdmad}{1.17}
\newcommand{\RRabNoDriftKurt}{4.8}
\newcommand{\RRabNoDriftSdmad}{1.15}
\newcommand{\RRabNsyn}{400}
\newcommand{\RRabNreal}{276}

\newcommand{\RRabModAmpRealMed}{1.4}
\newcommand{\RRabModAmpRealPn}{12.7}
\newcommand{\RRabModPhaRealMed}{0.0016}
\newcommand{\RRabModPhaRealPn}{0.0127}
\newcommand{\RRabModAmpSynMed}{0.9}
\newcommand{\RRabModAmpSynPn}{1.7}
\newcommand{\RRabModPhaSynMed}{0.0095}
\newcommand{\RRabModPhaSynPn}{0.0149}
\newcommand{\WLo}{0.98}
\newcommand{\WHi}{1.02}

\newcommand{\MaxRnoise}{0.021}
\newcommand{\MaxRnoiseReal}{0.31}

\newcommand{\pcell}[2]{\parbox[t]{#1}{\strut\hspace{0pt}#2\strut}}
\newcommand{\rcell}[2]{\parbox[t]{#1}{\raggedright\strut\hspace{0pt}#2\strut}}

\shorttitle{Difficulty-calibrated synthetic light curves}
\shortauthors{Lohia \& Mahabal}

\makeatletter
\let\orig@section\section \def\section{\@secpenalty=5000 \orig@section}
\let\orig@subsection\subsection \def\subsection{\@secpenalty=5000 \orig@subsection}
\let\orig@paragraph\paragraph \def\paragraph{\@secpenalty=-300 \orig@paragraph}
\makeatother
\begin{document}

\title{Synthetic Training Sets No Easier Than the Survey: Difficulty-Calibrated
TESS Light Curves for Machine Learning}

\author{Tejas Lohia}
\altaffiliation{Equal contribution.}
\affiliation{Indian Institute of Technology Gandhinagar, Gandhinagar, Gujarat 382055, India}
\affiliation{California Institute of Technology, Pasadena, CA 91125, USA}
\email{tejas.lohia@iitgn.ac.in}

\author{Ashish Mahabal}
\altaffiliation{Equal contribution.}
\affiliation{California Institute of Technology, Pasadena, CA 91125, USA}
\email{aam@astro.caltech.edu}

\correspondingauthor{\href{mailto:tejas.lohia@iitgn.ac.in}{tejas.lohia@iitgn.ac.in} (T.~Lohia),\newline \href{mailto:aam@astro.caltech.edu}{aam@astro.caltech.edu} (A.~Mahabal)}

\begin{abstract}
Machine-learned period and class estimators for variable stars are trained and
evaluated on catalogue labels produced by earlier period searches, so they learn
the errors of those searches and the evaluation cannot reveal them. Synthetic
light curves have exact periods, but a model trained on synthetic data that is
easier than the survey can learn shortcuts, and its measured accuracy can
overstate its accuracy on real data. We therefore require each synthetic
class to be no easier than the same class in the survey. We measure fold
quality, residual scatter, noise-to-amplitude and period recoverability for
each class from a cohort of \BankNonUV\ periodic TESS light curves at
two-minute cadence. The \Nprior\ prior-eligible objects define the fold-quality
and residual-scatter targets; noise-to-amplitude is matched through the donor
window, and period recoverability sets the upper limit.
Our generator places light-curve shapes fitted to real stars onto real TESS
observing windows, and a search confirmed on an independent draw sets its
parameters so that every class clears the floors and recovery constraint. The delivered set of
\Ncurves\ labelled curves passes the same test, with median fold quality within
\AgreeTheta\% of its calibrated value. We train one period regressor on this
set and one on the same curves with the calibrated mechanisms switched off, and
test both on real held-out stars. Without using any catalogue label, the
calibrated model's period folds the star more cleanly on \TrPairWin\% of the
stars where the two models disagree. Against catalogue periods, it recovers
a pooled \TrCalHit\% against \TrNaiveHit\%.
\end{abstract}


\section{Introduction} \label{sec:intro}

Supervised models that estimate the period or class of a variable star are
trained on catalogue labels, whether they use engineered features
\citep{richards2011,long2012,kim2016} or learn directly from the light curve
\citep{naul2018,aguirre2019,becker2020,jamal2020}, and survey pipelines are
built the same way \citep{mahabal2019,audenaert2021}. Period labels are the
output of earlier period searches \citep{drake2014,chen2020,gao2025} and
inherit the failure modes of those searches
\citep{graham2013,vanderplas2018}. For period estimation, these errors
constitute systematic label noise, which differs from the random label noise
considered by noise-robust training methods
\citep{frenay2014,northcutt2021}.

Systematic noise damages training and evaluation in two ways. In training, the
errors are correlated with what the model can see. A search that returns a
harmonic of the true period does so more often for stars of a particular shape,
so the wrong labels are concentrated among stars that look alike rather than
scattered across the sample. In evaluation, that bias becomes the standard. An
evaluation against the same catalogue therefore cannot distinguish a correct
period prediction from one that reproduces the catalogue's error.

Catalogue periods do not always produce the cleanest photometric fold.
Refitting the period against the light curve can reduce the phase dispersion,
particularly for eclipsing binaries: \AliasEW\% of contact binaries and
\AliasEA\% of detached systems retained for the class priors clear the
half-period threshold of \S\ref{sec:data}. For eclipsing binaries this can
reflect photometric symmetry rather than an incorrect orbital period.
Catalogue labels therefore should not be treated as exact ground truth for
training or evaluation.

Synthetic light curves remove the circularity. A curve generated at a chosen
period carries that period as its label by construction, so training and
evaluation are both well defined. The coverage of period, amplitude and
morphology can also be designed rather than inherited from the real sample,
whose distribution reflects both the survey's selection and the cuts applied to
it \citep{kessler2019,martinezpalomera2022,claytor2022,hlozek2023}. Exact
labels are not sufficient, however. A synthetic set can still be easier than
the survey it is meant to represent. Because its labels are exact, a model can
be scored precisely on the synthetic task without the harder problem ever
entering the evaluation.

\subsection{The requirement is one-sided}

Write $D$ for any scalar that grows as the label becomes harder to recover from
the photometry, $D_{\rm real}$ on the survey and $D_{\rm syn}$ on the training
set. If $D_{\rm syn} < D_{\rm real}$, the model is trained on an easier problem
than the survey on which it will be applied. The model may exploit patterns
that hold in the easier synthetic problem but not in real data, such as locating
a sharp feature without averaging, rather than learning what the harder problem
requires. This is shortcut learning \citep{geirhos2020}. The difference between
the two data sets is a distribution shift
\citep{shimodaira2000,quinonero2009,bendavid2010}, and at matched class
composition the reported accuracy is an upper bound on accuracy over the survey,
with no error bar attached.

If $D_{\rm syn} > D_{\rm real}$, the model may underperform what it could
achieve on the survey, but on the same terms the reported accuracy is a lower
bound. The two cases are asymmetric, so the requirement is a floor rather than a
match:

\begin{equation}
D_{\rm syn} \;\geq\; D_{\rm real} \quad \text{for every class and every floored } D,
\label{eq:floor}
\end{equation}

subject to the label remaining recoverable (\S\ref{sec:diff}).

Making Eq.~(\ref{eq:floor}) operational requires three things: difficulty
statistics $D$, estimators of them that behave identically on real and synthetic
photometry, and a generator with a setting that satisfies every floor at once.

Simulations are established practice for supervised learning where reliable
labels are unavailable \citep{shallue2018,hon2018,pearson2018,claytor2022}, and
injection-recovery experiments are widely used to assess period-finding methods
\citep{aigrain2015}. Here labels are available but cannot be treated as
reliable, so the simulation must be calibrated to the survey class by class.

\subsection{Contributions}

\begin{figure*}[t]
\centering
\includegraphics[width=\textwidth]{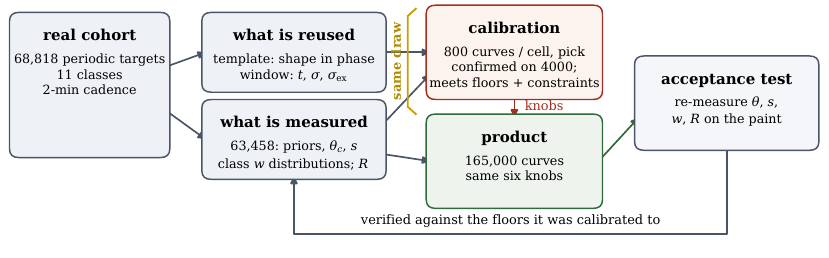}
\caption{The pipeline. Everything reused from a real star is stripped of its
label: a template stores a shape in phase with the period divided out, and a
donor window stores only times, error bars and an excess-noise estimate. The
knobs are chosen on a small painted sample and the product is a large one, so
both paths draw the donor, the template, the amplitude and the $\theta$ ruler from one shared sampler
(\S\ref{sec:pop}). The acceptance test re-measures the product against the
floors the calibration was pinned to.}
\label{fig:schematic}
\end{figure*}

\begin{enumerate}\itemsep1pt
    \item We formulate a one-sided difficulty requirement for synthetic training
    data, $D_{\rm syn} \geq D_{\rm real}$, using four per-class statistics.
    Fold quality and residual scatter set floors, noise-to-amplitude is matched
    through the donor window, and period recoverability sets the upper limit.
    We develop
    estimators for these quantities and validate them against known signals,
    so that the same measurements can be compared on real and synthetic
    photometry.

    \item We construct a measurement-driven generator whose mechanisms are
    constrained by the observed morphology of each class rather than fitted
    freely, and calibrate its parameters against the difficulty floors with an
    independent confirmation draw (Fig.~\ref{fig:schematic}). Amplitude variation, correlated noise,
    phase variation, and secondary modes each enter in a form determined by
    the class. The curves are painted onto real observing windows using
    cross-validated templates.

    \item We deliver a class-balanced set of \Ncurves\ labelled light curves
    across eleven classes and re-measure the difficulty floors on the delivered
    photometry. We show that calibration and production must use the same
    sampler. When they do not, one generator mechanism can supply variation
    that should have come from another, leaving individual classes below their
    floors even when the aggregate statistics remain near target.

    \item We show that the floors have consequences for training. A period
    regressor trained on the calibrated set is compared against one trained on
    the same curves with the calibrated mechanisms switched off, on held-out
    real photometry. The comparison folds each real curve at each model's
    predicted period, so it does not depend on catalogue labels, and the
    calibrated model gives the cleaner fold where the two disagree. The
    catalogue-scored result is reported separately as corroborating evidence.
\end{enumerate}

\section{Data and cleaning} \label{sec:data}

Our cohort is built from Table~5 of \citet{gao2025}, which lists \CatN\ TESS
\citep{ricker2015} targets with a variability type and a period. The catalogue
does not specify a sector, so for each target we take the earliest sector with
two-minute-cadence photometry at MAST and use its Presearch Data Conditioning
light curve from the Science Processing Operations Center pipeline
\citep[SPOC;][]{jenkins2016,smith2012,stumpe2012,stumpe2014}.

\subsection{Sample and measurements} \label{sec:sample}

Of these, \NoLC\ have no such light curve, leaving \Ncohort\ objects in sectors
\SectorLo--\SectorHi\ with $\Npoints\times10^{9}$ measurements
$(t_i, m_i, \sigma_i)$. The \CatUV\ UV~Ceti flare stars among them are not
periodic, so they give no template and no period to the class priors, leaving
\BankNonUV\ objects. Their windows remain available as noise donors.

We work in magnitudes, $m = -2.5\log_{10}F$. The zero point is instrumental, so
every quantity below is a magnitude difference. A measurement is kept if $t_i$,
$m_i$ and $\sigma_i$ are finite and $0 < \sigma_i < 0.5$~mag.

\subsection{Cleaning} \label{sec:clean}

Outliers are removed in two stages. A measurement is nominated when its
residual about a reference model exceeds $k$ local standard deviations. On the
phase-model branch it is removed unless both corroboration tests agree; on the
time-model branch recurrence is unavailable and contiguity alone applies. The
reference is a phase model at the catalogue period, used when the fold explains
enough of the variance, and a local-linear model in time otherwise, with
$k = 4.5$ in the first case and $6$ in the second
(Appendix~\ref{app:clean}). The phase model is
a tricube-weighted local-linear fit \citep{cleveland1979,fan1996} whose
bandwidth is chosen per phase node, so it follows an eclipse wall and stays
smooth elsewhere.

On the phase-model branch a nominated measurement is acquitted when two
witnesses agree. The witnesses are contiguity, because a real excursion
occupies a run of measurements, and recurrence, because it repeats at the same
phase in another cycle. Each witness needs at least two other measurements
that deviate in the same direction. For contiguity they must lie within
$0.02$~d. For recurrence they must lie within $0.004$ in phase in a different
cycle (Eq.~\ref{eq:witness}). The conjunction is needed because
a scattered-light ramp is contiguous but does not recur in phase, while an
eclipse is both.

The cleaner is tested against known truth by injecting eclipses into real light
curves, two limb-darkened spheres on a Keplerian orbit
\citep{prsa2011,prsa2022}, with depth, duty cycle and grazing set per injection.
Measured against a 600-object sample of EA, EB and EW systems folded at their
refined periods, the grid covers 92\% of them in depth and 94\% in
primary-eclipse width taken at 20\% of full depth. Taken at 10\% of full depth
the width coverage falls to 35\%, because a contact system is in eclipse across
most of its phase, so the test bounds the cleaner on detached morphologies more
tightly than on contact ones. Of \NdipInj\ injections deeper than $0.05$~mag,
\ErasePACE\% lose more than half their depth, and \OOSremoved\% of
out-of-eclipse measurements are removed. The limit is resolution. Below about seven measurements inside one eclipse, $W_1$
has too few neighbours and the eclipse is removed as an outlier. This affects
1.0\% of real EA, EB and EW objects, whose median eclipse spans 46 measurements.

\subsection{Period refinement}

The catalogue period of each object is refined against its cleaned photometry
by minimising the fold quality $\bar\theta$ of \citet{stellingwerf1978}, defined
in Eq.~(\ref{eq:theta}), over a grid of 81 frequencies centred on the catalogue
frequency at a spacing of $\Delta f = 1/(5T)$, with $T$ the baseline.

\subsection{Templates, priors and donors}

The cohort supplies three things to the generator, each selected differently.
A template is a light-curve shape in phase. A class prior is a distribution of
period and amplitude. A donor window is a set of observation times, error bars
and an excess-noise estimate. An object can contribute one, two or all three.

A template is fitted to every object that passes the detection gate of
Appendix~\ref{app:amp} and whose window covers at least 2.5 cycles at the
catalogue period. \Nlowsnr\ objects fail the gate or have no measurable amplitude, and \Npartial\ cover too few
cycles, leaving \NtmplCls\ templates.

A donor window is taken from every object with at least 100 measurements
outside the transfer-test hold-out, irrespective of class and of whether a
template was fitted to it. The \Npartial\ objects with too few cycles, the
\Nlowsnr\ excluded at the gate and the \CatUV\ flare stars all remain available
as donors, since a window carries the sampling and the noise of a real
observation and nothing about the star's variability.

The class priors of Table~\ref{tab:classes} are measured on the \Nprior\
templated objects whose refined period satisfies $P \leq 27$~d and which do
not trigger the harmonic test. The 27~d bound is the length of a sector, and it
applies only to the long-period tail that the generator draws for windows
covering few cycles (\S\ref{sec:gen}). Refinement can move a period away from
the catalogue value, so the refined periods in Table~\ref{tab:classes} run past
the roughly 11~d that the 2.5-cycle requirement imposes at the catalogue
period.

The harmonic test compares the fold quality at the catalogue period with the
fold quality at half of it, both minimised on the local grid, and flags an
object when the half-period value is below 0.85 of the catalogue one. For
reporting only, applying the same ratio to eclipsing binaries shows that the
half-period fold clears it for \AliasEW\% of contact binaries and \AliasEA\% of
detached systems retained for the class priors. This does
not by itself make the catalogue orbital period wrong: a sufficiently
symmetric eclipsing-binary light curve can fold more compactly at half the
orbital period because the two eclipses are superposed, a known failure mode of
period searches on eclipsing binaries \citep{graham2013,vanderplas2018}. Eclipsing binaries are
therefore exempt from the half-period test and are instead tested at twice the
catalogue period. They are flagged when the doubled fold clears the same 0.85
ratio and shows a secondary eclipse at least 0.15 as deep as the primary.
\NharmCut\ objects are flagged and \NtmplLongP\ exceed 27~d, with \Noverlap\ in
both.

\begin{figure*}[t]
\centering
\includegraphics[width=\textwidth]{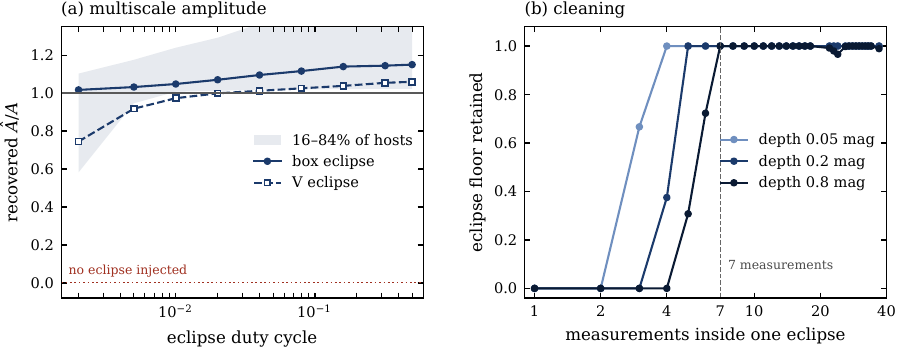}
\caption{Validation of the two estimators against injected signals. Synthetic
eclipses, two limb-darkened spheres on a Keplerian orbit, are added to 132 real
TESS light curves of non-eclipsing hosts, so that sampling, gaps and noise are
real while depth, duration and shape are known. (a) Amplitude of
Eq.~(\ref{eq:amp}) over injected amplitude, for box and V eclipses of 0.2~mag,
against duty cycle, with the median and 16--84\% band over hosts. The estimator
runs high on broad eclipses and low on narrow ones, by up to 15\% and 25\%.
Dotted: the same hosts with nothing injected. (b) Fraction of the eclipse floor
kept by the cleaner of \S\ref{sec:clean}, against measurements inside one
eclipse, for three depths, median over 132 hosts.}
\label{fig:est}
\end{figure*}

\section{Difficulty, measured} \label{sec:diff}

Four statistics are computed by the same code on real and synthetic curves.
Fold quality and residual scatter set floors, noise-to-amplitude is matched
through the donor window, and period recoverability sets the upper limit.

\subsection{Fold quality} \label{sec:foldquality}

Fold quality is the phase-dispersion statistic $\theta$ of
\citet{stellingwerf1978}, the pooled within-bin variance of a phased light
curve divided by its total variance, computed on $n_b = 15$ bins holding at
least two points each. We average it over $J = 1440/n_b$ equally spaced bin
origins and write the average $\bar\theta$, which costs one cumulative sum
(Appendix~\ref{app:theta}). The class floor is

\begin{equation}
\thc=\med_{\rm class}\;\min_{|j|\leq40}\bar\theta\!\left(\frac{1}{f_0+j\,\Delta f}\right),
\qquad \Delta f=\frac{1}{5T},
\label{eq:thetac}
\end{equation}

with $f_0$ the catalogue frequency and $T$ the baseline. Synthetic $\theta$ is
minimised over the same local grid.

\subsection{Amplitude}

Amplitude $A$ is the denominator of the two statistics of \S\ref{sec:sw}, and
must see a feature occupying as little as $0.2\%$ of the phase. For each bin
count $K_k$ on the ladder $\{25,50,\dots,3200\}$ we take the range of the $K_k$
folded bin medians and subtract in quadrature the range noise alone would give:

\begin{equation}
\begin{gathered}
A=\max_k\sqrt{\max\!\left({\rm ptp}_k^2-\Lambda_k^2,\;0\right)},\\
\Lambda_k=c\,\gamma\,\frac{\sigma_k}{\sqrt{n_k}}\sqrt{2\ln K_k},
\end{gathered}
\label{eq:amp}
\end{equation}

with $\gamma=\sqrt{\pi/2}$ the standard error of a median relative to a mean,
$\sigma_k$ the robust scatter about the binned model, $n_k$ the median bin
occupancy, and $\sqrt{2\ln K}$ the extreme-value range scale for $K$ normal bin
medians \citep{leadbetter1983}. The constant $c=3.0$ is fixed on a flat-star
null (Appendix~\ref{app:amp}). A broad signal is measured at a coarse scale
where $\Lambda_k$ is negligible, a narrow eclipse at a fine one, and a constant
star returns zero (Fig.~\ref{fig:est}a).

\subsection{Residual scatter and noise-to-amplitude} \label{sec:sw}

Two statistics measure the residual variability and the measurement noise
relative to the signal amplitude. The first, $s$, is the scatter about the
fold. The second, $w$, is the photometric noise alone, formal errors plus the
excess over them.

\begin{equation}
s=\frac{\sreal}{A/2},\qquad
w=\frac{\sigma_{\rm w}}{A/2},\qquad
\sigma_{\rm w}^2=\med_i(\sigma_i)^2+\sigma_{\rm ex}^2 .
\label{eq:sw}
\end{equation}

Dividing by the half amplitude makes both independent of how bright a star is,
so a class floor holds across its members. It also puts the two on one scale,
where $s\approx w$ means the residual is photon noise and $s\gg w$ means
non-coherent variability.

The scatter about the fold, $\sreal$, is the median absolute deviation of the
residuals about an interpolated phase median, scaled to a standard deviation
(Appendix~\ref{app:sex}). The number of phase bins is set so that each holds
about 100 points, which is fine enough for the medians to follow the shape of
the fold and coarse enough that the shape does not inflate $\sreal$.

The excess over the formal errors, $\sigma_{\rm ex}$, comes from the second
finite difference of the magnitudes over gap-free triples
(Appendix~\ref{app:sex}), the successive-difference estimator of
\citet{vonneumann1941} in the robust form of \citet{stoehr2008}. A sinusoid of
period $P$ enters the $k$th difference with gain $|2\sin(\pi\delta t/P)|^k$. At
$\delta t=2$~min and $P=72$~min this is 0.17 for $k=1$ and 0.03 for $k=2$, so
the second difference measures the photometry rather than the star.

\subsection{Period recoverability}

Increasing difficulty has a limit. If noise overwhelms the signal, the period
can no longer be recovered from the photometry, and a curve carries no
information about its label. We therefore measure the period recoverability
$R$, the fraction of curves in a class for which a period search near the
label returns the label or one of its low-order harmonics. Whereas
$\bar\theta$ and $s$ set lower limits on difficulty, $R$ sets an upper limit,
and so enforces the condition in Eq.~(\ref{eq:floor}) that the label remain
recoverable.

The label $P$ is the generated period for a synthetic curve and the refined
catalogue period for a real one. We search a grid uniform in frequency \citep{ivezic2014,vanderplas2018} over
$f \in [1/2.5P,\; 1/0.4P]$ at a step of $\Delta f = 1/(4T)$, and take the period
$\hat P$ that minimises $\bar\theta$.
The curve counts as recovered if $\hat P$ lies within 10\% of $P$ multiplied
by a member of $\mathcal{H}$, and $R$ is the mean of this indicator over the
curves of a class,
\begin{equation}
R = \left\langle \mathbb{1}\left[\min_{h\in\mathcal{H}}
\frac{|\hat P/P - h|}{h} < 0.10\right] \right\rangle,
\label{eq:R}
\end{equation}
with $\mathcal{H} = \{\tfrac13, \tfrac12, 1, 2, 3\}$. Harmonics count as
recovered because a fold-based search, and the catalogue, can return a harmonic
of the period. So defined, $R$ measures
whether the period is detectable, independently of which harmonic the search
returns.

The frequency step must be fine enough that folding at a grid point near the
true period does not blur the light curve. The tolerable step shrinks at short periods
(Appendix~\ref{app:grid}). A grid uniform in frequency satisfies this at every period, while a logarithmic
grid has a fixed fractional step that is too coarse at short periods. The
difference is not marginal. On real contact binaries, which sit at a few tenths
of a day, a 400-point logarithmic grid recovers 24\% of periods against 100\%
here. This grid is distinct
from the local grid of Eq.~(\ref{eq:thetac}), which refines the catalogue
period at a step of $1/(5T)$.

A synthetic class must satisfy $\Rsyn \geq 0.9\,\Rreal$, so its curves may be
at most 10\% less recoverable than the real curves of the same class. We
measure $\Rreal$ with the same search on up to 1,200 real curves per class.

\section{Templates} \label{sec:templates}

The generator builds each synthetic curve from a template, the shape of a real
light curve in phase with its period divided out. Each of the \NtmplCls\ curves
is folded at its refined period and fitted with six Fourier orders and a
Gaussian process on the phase circle, with a binned median as fallback.
Blocked cross-validation selects between the Fourier and Gaussian-process
candidates. The resolution is set per curve by the data, and one pass scores
every candidate on every fold.

\paragraph{Unit of error.} The SPOC errors $\sigma_i$ understate the scatter
about the fold by a median factor of \SigRatioMed\ (\SigRatioLo\ to
\SigRatioHi\ across classes), so no template fit or cross-validation score uses
them. Every score below is in units of $\sreal$ (\S\ref{sec:sw}).

\paragraph{Fourier candidates.} A Fourier series in phase
\citep{simon1981} at orders $o\in\mathcal{O}=\{2,4,6,8,12,16\}$, fitted by
unweighted ridge least squares \citep{hoerl1970} with $\lambda=10^{-4}$.

\paragraph{Gaussian-process candidate.} To resolve features narrower than the
highest Fourier order, we also fit a Gaussian process on the phase circle
\citep{rasmussen2006,aigrain2023} with the periodic kernel of
\citet{mackay1998}, the period fixed at one cycle and the noise at
$\sreal^2$. The likelihood depends on the points in a phase cell only through
their mean and their count, so the fit runs on 200 cells and is evaluated on
600, a phase resolution of $8\times10^{-4}$ against a shortest length scale of
$5\times10^{-3}$ (Appendix~\ref{app:tmpl}). A 40-bin phase median is a fallback
candidate.

\paragraph{Blocked cross-validation.} Held-out data must be contiguous in time,
since adjacent measurements two minutes apart are not independent
\citep{burman1994,bergmeir2012,roberts2017}. The time-ordered points form
$K=5$ blocks, each a continuous fifth of the sector.

The score is the held-out squared residual summed over the five blocks, in
units of $\sreal^2$, so a candidate that fits to the noise scores 1.

The template is the lowest-scoring candidate, refitted on all points. It is
replaced by the binned median where it leaves $\chi^2_{\rm red}>5$ or covers
less than 80\% of the phase and the median does better. This happens on
\BinnedShare\% of curves. No step is random, so every template re-runs bit for
bit.

\begin{deluxetable*}{lrrrrrrrrrrc}
\tabletypesize{\small}
\tablecaption{The eleven classes, measured on the real cohort. $\thc$ is a
floor and IQR\,$\theta$ the spread target of Eq.~\eqref{eq:L34}; the last three
columns are drawn from directly.
\label{tab:classes}}
\tablehead{
\colhead{class} & \colhead{$N_{\rm cat}$} & \colhead{$N$} &
\multicolumn{3}{c}{$\log_{10}(P/{\rm d})$} &
\colhead{$d\log A/d\log P$} & \colhead{$\thc$} & \colhead{IQR\,$\theta$} &
\colhead{partial} & \colhead{outlier} & \colhead{2-mode} \\
\cline{4-6}
& & & \colhead{$p_{10}$} & \colhead{$p_{50}$} & \colhead{$p_{90}$} & & & & & & }
\startdata
RR\,Lyr c/d & 139 & 111 & $-0.58$ & $-0.49$ & $-0.41$ & $-0.07$ & 0.023 & 0.010 & 0.000 & 0.075 & -- \\
HADS & 184 & 158 & $-1.10$ & $-0.95$ & $-0.75$ & $-0.20$ & 0.034 & 0.056 & 0.000 & 0.028 & yes \\
Cepheid & 184 & 148 & $+0.30$ & $+0.68$ & $+1.09$ & $+0.04$ & 0.036 & 0.180 & 0.101 & 0.031 & -- \\
RR\,Lyr ab & 333 & 276 & $-0.36$ & $-0.25$ & $-0.16$ & $-0.26$ & 0.050 & 0.020 & 0.000 & 0.048 & -- \\
EW & 1,301 & 932 & $-0.59$ & $-0.48$ & $-0.22$ & $+0.41$ & 0.074 & 0.033 & 0.000 & 0.025 & -- \\
EB & 404 & 253 & $-0.44$ & $-0.14$ & $+0.43$ & $+0.04$ & 0.105 & 0.118 & 0.042 & 0.037 & -- \\
EA & 3,938 & 3,175 & $-0.10$ & $+0.32$ & $+0.65$ & $-0.18$ & 0.418 & 0.327 & 0.105 & 0.008 & -- \\
ROT & 36,740 & 32,801 & $-0.20$ & $+0.68$ & $+1.26$ & $-0.30$ & 0.502 & 0.393 & 0.045 & 0.001 & -- \\
$\gamma$\,Cas & 23,641 & 20,509 & $-1.26$ & $+0.35$ & $+1.26$ & $-0.01$ & 0.565 & 0.352 & 0.084 & 0.008 & -- \\
YSO & 277 & 253 & $-0.11$ & $+0.75$ & $+1.23$ & $+0.24$ & 0.564 & 0.366 & 0.048 & 0.003 & -- \\
$\delta$\,Sct & 4,887 & 4,842 & $-1.63$ & $-1.32$ & $-0.98$ & $+0.71$ & 0.748 & 0.209 & 0.000 & 0.013 & yes \\
\enddata
\tablecomments{$N_{\rm cat}$: objects of that class in \citet{gao2025} before
any cut, under their names (CEP, RRc/RRd, GCAS and DSCT for Cepheid, RR\,Lyr
c/d, $\gamma$\,Cas and $\delta$\,Sct). $N$: after the cuts of \S\ref{sec:data}.
The $\log_{10}P$ percentiles are of the refined period. ``partial'': fraction of
objects whose window covers fewer than 2.5 cycles at the catalogue period,
which the generator uses as the probability of drawing a partial window
(\S\ref{sec:gen}). ``outlier'': fraction of points that remain photometric
outliers after cleaning. ``2-mode'': classes admitting a second pulsation
mode.}
\end{deluxetable*}

\begin{figure*}[t]
\centering
\includegraphics[width=\textwidth]{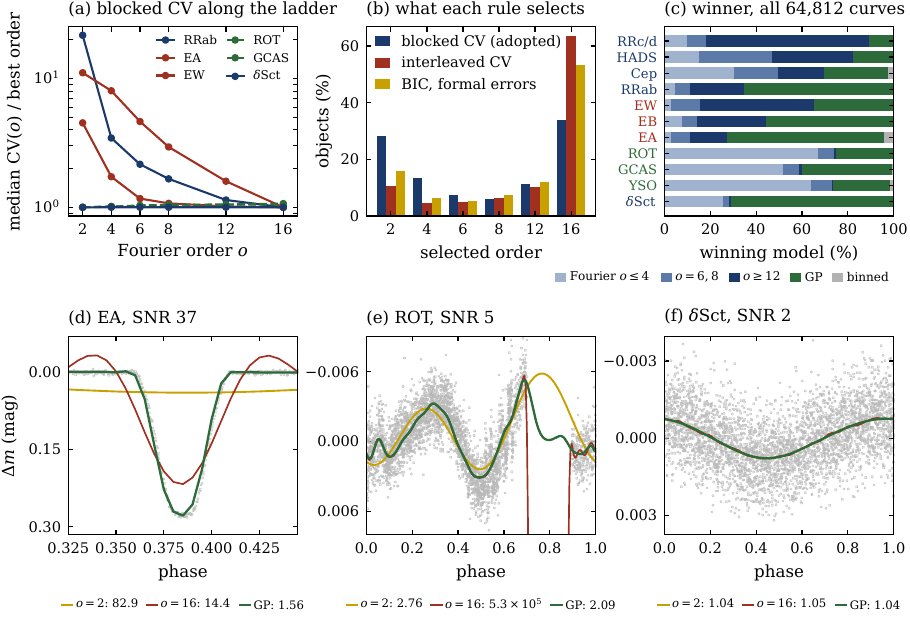}
\caption{Template selection. (a) Median blocked CV along the Fourier ladder,
relative to each class's best order, \NladPer\ objects per class, with smooth
classes dashed. (b) Order selected by blocked CV (adopted), interleaved CV, and
BIC on the formal errors. (c) Winning candidate over all \NtmplCls\ curves.
(d--f) Real folds with the order-2, order-16 and GP fits, each panel labelled
with its CV below. A narrow detached eclipse, drawn from the \GPtwoxEA\% of
detached eclipsers where the GP halves the held-out error. A rotator where
order 16 oscillates across the phase gap a held-out block leaves. A
$\delta$\,Scuti star where every candidate reaches $\mathrm{CV}\approx1$.}
\label{fig:templates}
\end{figure*}

\paragraph{What the cross-validation selects.} Every candidate is scored on
every object for \NladPer\ benchmark objects per class (Fig.~\ref{fig:templates}).
The candidate ladder separates the classes. Detached eclipsers improve by a
factor of \EAladder\ from order 2 to order 16, while rotators are best at order
2 and worsen by \ROTladder\% by order 16.

The GP has lower held-out error than the best Fourier order on \GPwinEA\% of
detached eclipsers and \GPwinRRab\% of RR\,Lyrae ab, and halves it on
\GPtwoxEA\% of the former. The cause is resolution. Order 16 cannot represent
structure narrower than about $1/32$ of the cycle, and it is the best Fourier
order for \FsixteenCeilEA\% of detached eclipsers. On eclipses of 2 to 6\%
duty, order 16 recovers 60 to 90\% of the depth and rings at about 10\% of it,
while the GP matches a 400-bin phase median to 0.1\%
(Fig.~\ref{fig:templates}d). Over the cohort the GP is chosen for \GPshare\% of
curves, \GPshareEA\% of detached eclipsers, \GPshareRRab\% of RR\,Lyrae ab and
\GPshareROT\% of rotators.

Two alternatives to blocked cross-validation were scored on the same objects
(Fig.~\ref{fig:templates}b). Interleaved folds, $b_i=i\bmod5$, leave every
held-out point with trained neighbours two minutes away, so non-periodic
structure is interpolated rather than predicted, and order 16 is selected for
\PickInterSixteen\% of objects against \PickBlockSixteen\% with blocks.
Selecting by BIC \citep{schwarz1978} on the formal errors has the same effect
for a different reason, since those errors understate the scatter and so
inflate the misfit without inflating the penalty, giving order 16 for
\PickBICSixteen\% against \PickBICrealSixteen\% at $\sigma=\sreal$. Both
therefore favour flexibility for reasons unrelated to the morphology, and a
template fitted that way can carry structure the star does not have into the
curves painted from it.

For $\delta$\,Scuti stars the choice does not matter. Every candidate has a
median CV of 1.01, and the spread of class-median CV across the seven
candidates is \DSCTspread\ against \EAspread\ for detached eclipsers.

\paragraph{Stored shape.} The stored shape is

\begin{equation}
g(\phi_k)=\frac{T(\phi_k)-\med\,T}{A_{\rm n}/2},\qquad
A_{\rm n}=Q_{99.5}(T)-Q_{0.5}(T),
\label{eq:shape}
\end{equation}

on 200 phase points, normalised by the range between the 0.5 and 99.5
percentiles. The trim is one grid point at each end, enough to discard a
Fourier overshoot at a sharp edge and no more. Widening it even to 2.5\% puts
the eclipse itself inside the tail, and synthetic detached eclipsers come out
$1.118\times$ too deep.

\section{The generator} \label{sec:gen}

\begin{figure}[t]
\centering
\includegraphics[width=0.85\columnwidth]{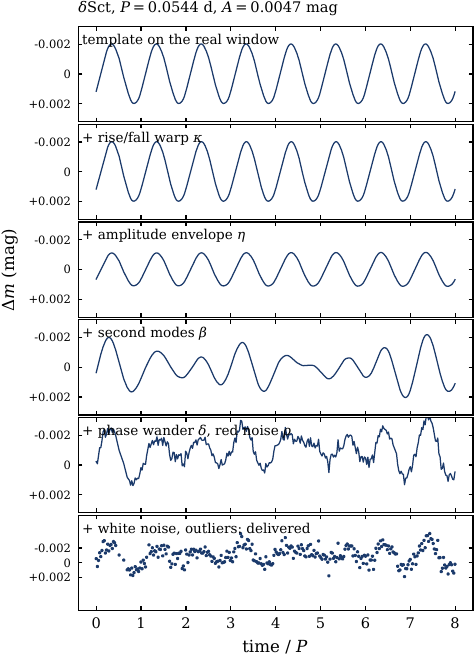}
\caption{One delivered $\delta$\,Scuti curve, built up in the order the
mechanisms of \S\ref{sec:fwd} enter, with the same template, window, period,
amplitude and random stream as the product. The top panel is the template alone
on the real observing window, each panel below adds one term of
Eq.~(\ref{eq:model}), and the bottom panel adds the window's own white noise
and outliers and is the curve as delivered. Eight cycles are shown, with the
ordinate at the drawn amplitude.}
\label{fig:buildup}
\end{figure}

One synthetic curve is made by taking a real template and painting it onto a
real observing window, with its period and amplitude drawn from the class prior
(Algorithm~\ref{alg:paint}). The template provides the variability shape with
its own period divided out, and the window provides the observation times and
error bars, so no part of the label comes from either source object.
Figure~\ref{fig:buildup} shows this construction step by step.

\subsection{Draws}

The period is drawn from a kernel density estimate of the class's own
$\log P$ distribution \citep[Scott bandwidth $\times1.3$;][]{scott1992},
redrawn until it falls inside the class support of Table~\ref{tab:classes}
padded by 0.2~dex and capped at 27~d. A fraction $f_{\rm part}$ of curves
instead takes a long period drawn log-uniformly up to 27~d, reproducing the
windows that cover few cycles. The amplitude then follows the class relation

\begin{equation}
\log A\,|\,P\sim\mathcal{N}\!\left(\alpha_c\log P+\beta_c,\,\varsigma_c^2\right),\;\;
A\in\big[A_c^{(0.5)},A_c^{(99.5)}\big],
\label{eq:ap}
\end{equation}

with $\alpha_c$ the least-squares slope, $\beta_c$ anchored at the class
medians, and $A$ redrawn at the same $P$ until it falls inside the class's
amplitude percentiles.

The generator needs templates that carry measurable variability without
importing known problems from the source sample. For each class we keep the
fitted templates whose peak-to-peak depth is at least four times the residual
scatter,

\begin{equation}
\mathcal{G}_c=\left\{T\in c:\;\frac{\max T-\min T}{2\sreal}\geq2\right\}\setminus(\mathcal{X}\cup\mathcal{H}_{\rm out}),
\label{eq:pool}
\end{equation}

where $\mathcal{X}$ contains the objects that fail the harmonic test of
\S\ref{sec:data}, whose source period is in doubt, and $\mathcal{H}_{\rm out}$
is a set of source objects held out so that the transfer test of
\S\ref{sec:transfer} runs on morphologies the generator never saw.

There is no upper period cut on the pool. A template stores the shape as a
function of phase, so its source period does not determine the period at which
it is later painted, and the \NpoolLongP\ templates with refined periods beyond
27~d are kept even though their periods do not enter the class prior.

The depth cut keeps \PoolKeep\% of the fitted templates and does not spend that
evenly, \PoolKeepEA\% of detached eclipsers surviving against
\PoolKeepDsct\% of $\delta$\,Scuti. What it removes is not faint morphology but
noise. The dropped $\delta$\,Scuti templates have a peak-to-peak of
\PoolDropDepth\ times their own residual at $\chi^2_{\rm red}=\PoolDropChi$, so
the fit found nothing to model. Nor is the surviving tail biased, since
$\delta$\,Scuti templates are sinusoids with \PoolSinDsct\% of their Fourier
power in the fundamental.

The donor window is matched to the class in noise-to-amplitude. A target
$w^\star$ is drawn from $F_c^w$, the real class distribution of $w$
(Eq.~\ref{eq:sw}), and the donor is a random one of the 25 whose
$\sigma_{\rm w}$ is nearest $w^\star A/2$. It supplies the observation times,
the error bars and the excess noise $\sigma_{\rm ex}$.

\subsection{Forward model} \label{sec:fwd}

A synthetic curve is a template placed at a drawn period, varied from cycle to
cycle, and observed through a real window. With $\phi(t)=(t/P)\bmod1$,

\begin{equation}
m(t)=m_0+S(t)+r(t)+\varepsilon(t)+o(t),
\label{eq:model}
\end{equation}

where $m_0$ is the baseline, $S$ the variable signal, $r$ correlated
variability, $\varepsilon$ measurement noise and $o$ outliers. The signal is

\begin{equation}
S(t)=\tfrac12 A\,a(t)\,g\!\left(\psi\!\left[\phi(t)+\delta\,z_2(t)\right]\right),
\label{eq:signal}
\end{equation}

with $g$ the stored shape, $A$ the drawn amplitude, $a$ an amplitude envelope
and $\delta z_2$ a phase wander. The warp $\psi(u)=u+\kappa\sin(2\pi u)/2\pi$
sets rise against fall, with $\kappa\sim\mathcal{N}(0,a_c^2)$ clipped to
$|\kappa|\leq0.4$ and $a_c$ a class-measured asymmetry scale. The template
therefore supplies the morphology, and the generator moves its amplitude and
phase without changing its shape.

The envelope and the wander are separate realisations, $z_1$ and $z_2$, of one
process, a sum of four sinusoids whose periods run between 0.4 and 2 times the
window length (Appendix~\ref{app:z}). Their strengths $\eta$ and $\delta$, and
the red-noise fraction $\rho$, are calibrated per class and scaled together per
curve by Eq.~(\ref{eq:het}).

The white term is $\varepsilon_i\sim\mathcal{N}(0,\sigma_i^2+\sigma_{\rm
ex}^2)$. The red term is an Ornstein--Uhlenbeck process
\citep{uhlenbeck1930}, the damped random walk of stellar and AGN variability
\citep{kelly2009,kelly2014,foremanmackey2017} and the time-correlated noise of
photometric time series \citep{pont2006}, of
standard deviation $\rho A/2$ and correlation time $\tau$,

\begin{equation}
r_i=\varrho_i\,r_{i-1}+\rho\tfrac{A}{2}\sqrt{1-\varrho_i^2}\;\epsilon_i,
\label{eq:ou}
\end{equation}
with $\varrho_i=e^{-(t_i-t_{i-1})/\tau}$ and $\epsilon_i\sim\mathcal{N}(0,1)$,
evaluated exactly in blocks (Appendix~\ref{app:ar1}). $o$ adds
$\pm(4$--$8)\sqrt{\sigma_i^2+\sigma_{\rm ex}^2}$ to a class-measured fraction of
measurements. The free knobs per class are the envelope depth $\eta$, red-noise
fraction $\rho$, wander $\delta$, second-mode strength $\beta$, $\tau$, and the heterogeneity $h$ of
Eq.~\eqref{eq:het}.

\subsection{Mechanisms constrained by morphology}

\paragraph{Envelope.} Pulsators and spotted stars take a multiplicative
log-normal envelope, since Blazhko modulation, mode beating and spot
evolution scale the whole light curve
\citep{blazhko1907,benko2010,breger2000,mcquillan2014}. Eclipsers take an
additive envelope of equal power.
\begin{equation}
a(t)=\exp\!\left(\eta z_1-\tfrac12\eta^2\right);\qquad
S_{\rm ecl}=S_0+\eta\,{\rm sd}(S_0)\,z_1,
\label{eq:amod}
\end{equation}

with $S_0$ the static signal. The multiplicative envelope is written as an
exponential rather than as $1+\eta z_1$, which agrees with it to first order but
turns negative on \EnvNegFrac\% of points at $\eta=0.8$ and inverts the light
curve. The additive form holds eclipse
depth fixed, as orbital geometry does, and moves the out-of-eclipse level,
where spots, ellipsoidal variation and reflection act \citep{prsa2011}. The
table compares the median residual excess kurtosis of 400 product curves
repainted at $\eta=\EnvEta$:

\begin{center}
\begin{tabular}{lrrr}
\hline
excess kurtosis & real & multiplicative & additive \\
\hline
EA & $\EnvEAReal$ & $\EnvEAGain$ & $\EnvEAAdd$ \\
EB & $\EnvEBReal$ & $\EnvEBGain$ & $\EnvEBAdd$ \\
EW & $\EnvEWReal$ & $\EnvEWGain$ & $\EnvEWAdd$ \\
\hline
\end{tabular}
\end{center}

\paragraph{Second modes.} $\delta$\,Scuti and HADS stars are often
multiperiodic \citep{breger2000,antoci2019}. Every curve in these classes
therefore takes two or three secondary sinusoids at $f_j=(1\pm\Delta_j)/P$ with
$\Delta_j\sim\mathcal{U}(0.05,0.40)$, and relative strengths
$r_j=\beta\,\mathcal{U}(0.45,0.95)$. They share the class amplitude with the
fundamental,

\begin{equation}
S\leftarrow
\frac{S+\sum_j r_j\frac{A}{2}\sin(2\pi f_jt+\varphi_j)}
{\sqrt{1+\sum_j r_j^2}},
\label{eq:beat}
\end{equation}

so $\beta$ controls how much power sits outside the fundamental at fixed total
amplitude (Appendix~\ref{app:beat}).

$\beta$ is calibrated separately for the two classes, $\delta$\,Scuti taking
\BeatDsct\ and HADS \BeatHads\ (Table~\ref{tab:calib}). Both clear every floor
at $\beta=0$, so what $\beta$ buys $\delta$\,Scuti is spread. Among the cells
clearing all three floors with the margin, the widest interquartile range of
$\theta$ reachable at $\beta=0$ is \BeatIqrZero$\times$ the real one, against
\BeatIqrBest$\times$ with second modes.

That spread has a cost. Eq.~(\ref{eq:beat}) gives the second modes no template,
so the labelled fundamental is the only component carrying one, and it is
always the largest. Real $\delta$\,Scuti stars show neither regularity. The
shape difference is \PoolSinGap\% of the power, and it is the amplitude
ordering that matters (\S\ref{sec:limits}). We keep $\beta=\BeatDsct$ and
record that ordering as a known shortcut. Setting $\beta=0$ gives a class that
is spread-limited, as the Cepheids are, and free of it.

\paragraph{Heterogeneity.} A single knob setting per class makes every curve in
that class equally hard, which the real classes are not. Each curve therefore
scales $(\eta,\rho,\delta)$ together by

\begin{equation}
u_i=\exp(h\,\xi_i),\qquad \xi_i\sim\mathcal{N}(0,1),\qquad \med\,u=1,
\label{eq:het}
\end{equation}

with $h$ calibrated per class. Without it the synthetic interquartile range of
$\theta$ reaches only \HzeroCeph\% of the real one for Cepheids and
\HzeroHADS\% for HADS. The Cepheids adopt $h=0$ (Table~\ref{tab:calib}) and remain
spread-limited.

\begin{algorithm}[tbp]
\caption{Paint one synthetic curve of class $c$.}
\label{alg:paint}
\begin{algorithmic}[1]
\Require knobs $(\eta,\rho,\delta,\beta,\tau,h)_c$; class priors
\Ensure $(t_i,m_i,\sigma_i)$ and exact label $P$
\State $P\sim{\rm KDE}_c$;\; $A\,|\,P\gets$ Eq.~\eqref{eq:ap};\; $g\sim\mathcal{U}(\mathcal{G}_c)$
\State $w^\star\sim F_c^w$;\; donor $\gets$ random of 25 nearest $\sigma_{\rm w}$ to $w^\star A/2$
\State $u\gets e^{h\xi}$;\; $(\eta,\rho,\delta)\gets u\cdot(\eta,\rho,\delta)$
\State draw $\kappa$, $z_1$, $z_2$
\State $S\gets$ Eq.~\eqref{eq:signal}, envelope by class (Eq.~\ref{eq:amod})
\If{$c$ is two-mode} $S\gets$ Eq.~\eqref{eq:beat}
\EndIf
\State $m\gets m_0+S+r+\varepsilon+o$ \Comment{Eqs.~\ref{eq:model},~\ref{eq:ou}}
\end{algorithmic}
\end{algorithm}

\section{Calibration} \label{sec:select}

For each class a knob cell is scored by painting $n_{\rm cal}=800$ curves and
measuring $(\thsyn,s_{\rm syn},\Rsyn)$ and ${\rm IQR}(\thsyn)$. With

\begin{equation}
d_\theta=\ln\frac{\thsyn}{\thc},\quad d_s=\ln\frac{s_{\rm syn}}{s_{\rm real}},\quad
d_{\rm IQR}=\ln\frac{{\rm IQR}_{\rm syn}}{{\rm IQR}_{\rm real}},
\end{equation}

a cell is feasible if $\Rsyn\geq0.9(1+\mu)\,\Rreal$, and feasible cells are ranked
lexicographically \citep{ehrgott2005} by

\begin{align}
\mathcal{L}_1&=\min(d_\theta-\lambda,0)^2+\min(d_s-\lambda,0)^2, \label{eq:L1}\\
\mathcal{L}_2&=\max(d_\theta,0)^2+\max(d_s,0)^2, \label{eq:L2}\\
\mathcal{L}_3&=\min(d_{\rm IQR},0)^2,\qquad
\mathcal{L}_4=\max(d_{\rm IQR},0)^2, \label{eq:L34}
\end{align}

with $\lambda = \ln(1+\mu)$. It first minimises
the shortfall below the floors raised by $\mu$, then keeps the cells within a
band of the smallest overshoot those reach, and among those minimises first the
spread shortfall and then the spread excess. $\mathcal{L}_1$ is one-sided
because Eq.~(\ref{eq:floor}) is. Appendix~\ref{app:select} justifies the band
and the order.

\paragraph{Margin and confirmation.} $\mu=0.02$ raises all three floors
(median $\bar\theta$, scatter, recovery) above the sampling error of the
comparison that chooses the cell. The bootstrap \citep{efron1979} standard error of
$\med\thsyn/\thc$ on the confirmation draw below is \SEconfLo--\SEconfHi\%
(\SEcalLo--\SEcalHi\% at $n_{\rm cal}=800$). A margin does not remove the second error
of a search on a noisy score. Every cell is painted from the same 800 draws, so cells differ only by their
knobs and the ranking does not reward a cell for having drawn an easy sample.
It still rewards one for having drawn a favourable noise realisation, and the
best of $\sim$\CellsMed\ noisy cells is biased toward those the noise flattered
\citep{cawley2010,varma2006}. The search therefore only nominates: the $K=24$
leading cells in the order of Eqs.~\eqref{eq:L1}--\eqref{eq:L34} are repainted
on an independent draw of $n_{\rm conf}=4000$ curves (fresh templates, periods,
amplitudes, donors and noise) and $\mathbf{k}^\star$ is chosen by the same
ranking on that draw alone. Results are reported against the unraised
floor. $\mu$ protects the choice of cell, not the delivered product:
Eq.~\eqref{eq:floor} is one-sided and asks only that a class be no easier than
real. Every class is on the hard side of it, EA most narrowly at
\CalTheta\ on the confirmation draw.

\paragraph{Search.} The full grid is \GridTwo\ cells for a two-mode class and
\GridOne\ otherwise, over the six knobs and the ranges given in
Table~\ref{tab:const}. The search visits \CellsLo\ to \CellsHi\ of them per
class in six stages, ending on the fine grid (Appendix~\ref{app:search}).

\subsection{The red-noise correlation time} \label{sec:frontier}

The correlation time $\tau$ is calibrated separately for each class because the
same timescale produces different amounts of correlated variability relative to
the stellar period. We initially fix $\tau=0.15T\approx3.8$~d, comparable to
the timescale of TESS scattered light and momentum dumps
\citep{ricker2015,jenkins2016}. For short-period stars this correlation extends
over many cycles. The effect is particularly strong for $\gamma$~Cas stars,
for which \GCASshort\% have $P<1$~d and one tenth have $P<\GCASpten$~d
\citep{rivinius2013}.

\begin{figure*}[t]
\centering
\includegraphics[width=\textwidth]{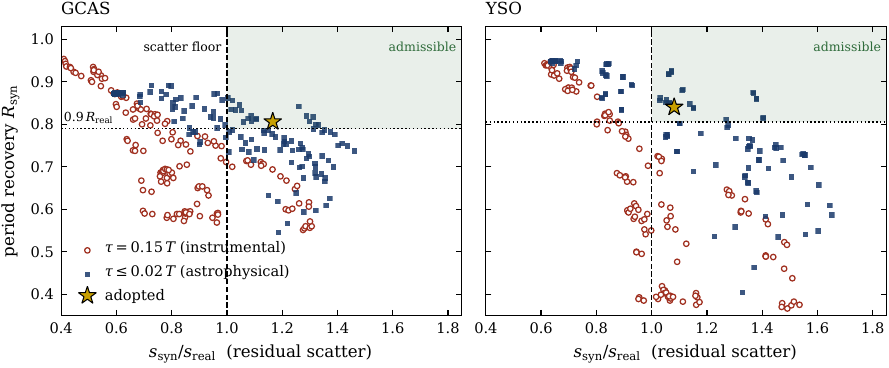}
\caption{Reachable region for $\gamma$\,Cas and YSO. Each point is one knob
cell of 800 painted curves; admissible cells lie above the recovery bar and
right of the scatter floor (shaded). Open red: $\tau=0.15\,T$. Filled blue:
$\tau$ calibrated. Star: adopted cell, on its confirmation draw.}
\label{fig:frontier}
\end{figure*}

The real $\gamma$~Cas sample has $s=\GCASs$ and $R=\GCASR$. With $\tau=0.15T$,
configurations satisfying the recovery criterion
$R\geq0.9R_{\rm real}=\GCASbar$ reach only $s=\FrontS$, while configurations
at the real scatter reach at most $R=\FrontR$
(Fig.~\ref{fig:frontier}). Allowing $\tau$ to vary removes this limitation, allowing both
$\gamma$~Cas and YSO to satisfy their difficulty floors. This shows that a
single correlation time is insufficient to reproduce the observed scatter and
recoverability across these classes.

Among the \NredCls\ classes with appreciable red noise ($\rho\geq0.4$),
$\delta$~Scuti selects $\tau/T=0.15$, rotators select $\tau/T=0.02$, YSO
selects $\tau/T=0.008$, and $\gamma$~Cas selects $\tau/T=0.003$. Even the
shortest timescale gives a lag-one autocorrelation of \TauLagOne, consistent with the
stochastic low-frequency variability of hot stars
\citep{bowman2019,bowman2020} and the aperiodic disk-driven variability of
young stars \citep{cody2014}.

{\addtolength{\tabcolsep}{4.4pt}
\begin{deluxetable*}{lrrrrrr|rrrrrr}
\tablecaption{Calibrated operating point and what it achieves, measured on
the independent confirmation draw of 4000 curves per class. Floors are
$\thsyn/\thc\ge1$ and $s_{\rm syn}/s_{\rm real}\ge1$; the recovery bar is
$\Rsyn\ge0.9\,\Rreal$. All eleven classes clear all three, the medians with
minima \CalTheta\ and \CalScat.\label{tab:calib}}
\tablehead{\colhead{class} & \colhead{$\eta$} & \colhead{$\rho$} &
\colhead{$\delta$} & \colhead{$\beta$} & \colhead{$\tau/T$} &
\colhead{$h$} & \colhead{$\thc$} & \colhead{ratio} & \colhead{$s_{\rm real}$} &
\colhead{ratio} & \colhead{$\Rreal$} & \colhead{$\Rsyn$}}
\startdata
RR\,Lyr c/d & 0.00 & 0.05 & 0.00 & --- & 0.150 & 0.8 & 0.023 & 1.109 & 0.050 & 1.107 & 1.00 & 1.00 \\
HADS & 0.05 & 0.05 & 0.01 & 0.00 & 0.008 & 0.4 & 0.034 & 1.115 & 0.065 & 1.289 & 1.00 & 1.00 \\
Cepheid & 0.05 & 0.05 & 0.01 & --- & 0.008 & 0.0 & 0.036 & 1.039 & 0.057 & 1.096 & 0.95 & 0.98 \\
RR\,Lyr ab & 0.00 & 0.00 & 0.01 & --- & 0.050 & 0.4 & 0.050 & 1.067 & 0.029 & 1.173 & 1.00 & 1.00 \\
EW & 0.00 & 0.05 & 0.00 & --- & 0.020 & 0.4 & 0.074 & 1.042 & 0.048 & 1.328 & 1.00 & 1.00 \\
EB & 0.00 & 0.00 & 0.01 & --- & 0.003 & 0.4 & 0.105 & 1.129 & 0.044 & 1.255 & 1.00 & 1.00 \\
EA & 0.00 & 0.02 & 0.01 & --- & 0.020 & 1.2 & 0.418 & 1.026 & 0.060 & 1.399 & 0.99 & 0.97 \\
ROT & 0.30 & 0.40 & 0.03 & --- & 0.020 & 0.0 & 0.502 & 1.158 & 0.569 & 1.055 & 0.92 & 0.85 \\
$\gamma$\,Cas & 0.45 & 0.60 & 0.01 & --- & 0.003 & 0.8 & 0.565 & 1.295 & 0.682 & 1.166 & 0.88 & 0.81 \\
YSO & 0.05 & 0.40 & 0.01 & --- & 0.008 & 0.8 & 0.564 & 1.180 & 0.599 & 1.082 & 0.89 & 0.84 \\
$\delta$\,Sct & 0.60 & 0.85 & 0.01 & 0.35 & 0.150 & 0.8 & 0.748 & 1.061 & 1.106 & 1.120 & 0.98 & 0.92 \\
\enddata
\tablecomments{$\eta$ envelope depth, $\rho$ red-noise fraction of the half
amplitude, $\delta$ phase-wander amplitude, $\beta$ second-mode strength (two-mode
classes only),
$\tau$ red-noise correlation time in units of the window length, $h$
heterogeneity (Eq.~\ref{eq:het}). ``ratio'' is synthetic over real. Fixed
settings and the remaining per-class inputs are in Appendix~\ref{app:params}.}
\end{deluxetable*}
}

\section{One sampler for calibration and product} \label{sec:pop}

The calibration and production paths must use the same sampling procedure. The
knobs are fitted on 800 curves per cell, while the final product contains
15,000 curves per class. Let $Q_{\rm cal}$ and $Q_{\rm prod}$ denote the joint
distributions of period, donor, template and amplitude produced by the two
paths, and let $\Theta$ denote the fold-quality operator. Calibration certifies
on the confirmation draw that
$\widehat{\mathbb{E}}_{Q_{\rm cal}}[D]\geq D_{\rm real}$, but this empirical
certification transfers to the product only when

\begin{equation}
Q_{\rm prod}=Q_{\rm cal}
\qquad\text{and}\qquad
\Theta_{\rm prod}=\Theta_{\rm cal}.
\label{eq:invariant}
\end{equation}

A mismatch between the calibration and production samplers need not be obvious
in the final statistics. Another generator mechanism can compensate for the
difference, leaving the headline statistic close to its target even though the
distribution of generated curves has changed. We therefore define each sampling
factor once and use the same implementation for both paths. Table~\ref{tab:inv} measures the effect of drawing each factor differently,
and Fig.~\ref{fig:donor} (Appendix~\ref{app:donor}) shows the donor row for each class.
Template selection is the fourth shared factor in $Q$. It is held identical
between calibration and production, but no alternative template pool is
evaluated here, so Table~\ref{tab:inv} does not assign it an effect size.

Some mismatches also move the synthetic data in the wrong direction. Because
$A$ is the denominator of $w$, failing to apply the amplitude constraint can
make a synthetic curve easier than the real class. Likewise,
$\bar\theta$ evaluated at the drawn period is generally larger than its
minimum over the frequency grid. Using this unminimised value to assess a
synthetic curve can therefore satisfy a floor defined by the minimised
statistic even when the underlying population is too easy.

\begin{deluxetable}{ll}[t]
\tabletypesize{\footnotesize}
\tablecaption{Three quantified mismatches in Eq.~\eqref{eq:invariant}, and
their effect on the product.\label{tab:inv}}
\tablehead{\colhead{shared definition} & \colhead{effect if not shared}}
\startdata
\rcell{2.9cm}{donor: $w^\star\sim F_c^w$, 25 nearest} &
\rcell{4.7cm}{uniform donor: $w$ ratio $\UnifYSO$ (YSO), $\UnifGCAS$ ($\gamma$\,Cas); \UnifNtheta\ classes below the $\theta$ floor, \UnifNscat\ below $s$} \\
\rcell{2.9cm}{amplitude: $[A_c^{(0.5)},A_c^{(99.5)}]$, redrawn} &
\rcell{4.7cm}{global cap: \AmpEWabove\% of EW above $A^{(99.5)}=\AmpEWclip$, up to \AmpEWmax~mag (real \AmpEWrealmax)} \\
\rcell{2.9cm}{ruler: grid minimum (Eq.~\ref{eq:thetac})} &
\rcell{4.7cm}{$\bar\theta(P)$: \RulerCls\ median \RulerHi\% high; a too-easy class passes}
\enddata
\end{deluxetable}

\section{The delivered set and its acceptance test} \label{sec:verify}

\subsection{Delivered synthetic set}

The final set contains \Ncurves\ synthetic light curves, with \PerClass\ per class.
Each curve records its period, amplitude, class, template and donor indices,
split assignment, $\hat P/P$, and recovery flag. The train, validation and test
sets are split by template within each class, so no template morphology appears
in more than one split. The set is class balanced. Weighting each class by its
count $N$ in Table~\ref{tab:classes} reweights it to the class proportions of
the real sample.

Cleaning, refinement, template fitting, donor selection, calibration,
generation and the transfer experiment take about 2.6~h in total on one
workstation with two GPUs.

\subsection{Checks on the delivered set}

The delivered set is checked independently of the calibration draw. We test
three properties. First, its fold quality, noise level and period recovery must
satisfy the class-specific difficulty requirements. Second, the quantities used
for calibration must remain consistent with the real sample. Third, production
must not introduce dependencies on the template or donor libraries or allow
templates to cross the data splits.

Seven checks are applied to the delivered file:

\begin{enumerate}
    \item A random sample of 2000 curves contains only finite values and has
    the expected donor-window lengths.

    \item In each class, the minimised fold quality satisfies
    $\theta_{\rm syn}/\theta_c\geq1$, with the interquartile-range ratio also
    reported against Eq.~(\ref{eq:L34}).

    \item The noise-to-amplitude ratio satisfies
    $w_{\rm syn}/w_{\rm real}\in[0.9,1.1]$.

    \item Period recovery satisfies
    $R_{\rm syn}\geq0.9R_{\rm real}$.

    \item Residual scatter $s$, re-measured on 300 painted curves per class,
    clears its class floor.

    \item The absolute correlation between $\log P$ and either template index
    or donor noise is no larger than in the real cohort.

    \item The train, validation and test splits partition the templates, so no
    template appears in more than one split.
\end{enumerate}

\begin{figure*}[t]
\centering
\includegraphics[width=\textwidth]{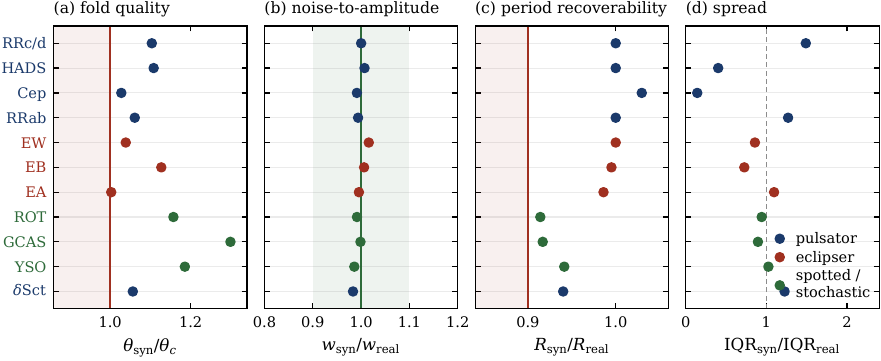}
\caption{Acceptance test on the delivered set, \PerClass\ curves per class.
Shading marks the inadmissible side: (a) synthetic folds may not be cleaner
than real ones; (c) recovery must reach 90\% of the real rate; (b) is
two-sided, band $\pm10\%$; (d) interquartile range of $\theta$ relative to the
real class (Eq.~\ref{eq:L34}).}
\label{fig:verify}
\end{figure*}

\begin{figure*}[t]
\centering
\includegraphics[width=\textwidth]{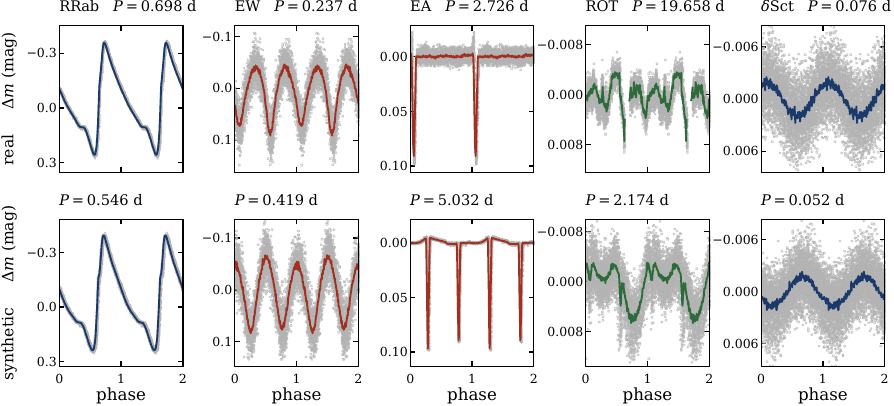}
\caption{Real (top) and synthetic (bottom) light curves folded over two
cycles; grey: two-minute measurements; line: 180-bin phase median. Each real
object is drawn from the 20 nearest the class median amplitude among the 300
nearest the class median $\theta$, excluding objects that fold better at a
harmonic. Each synthetic curve is drawn from the ten class members nearest that
object in $\theta$ and amplitude, at an independently drawn period. Magnitude
scale shared down each column.}
\label{fig:examples}
\end{figure*}

All seven checks pass for every class (Fig.~\ref{fig:verify}, Table~\ref{tab:verify}). Fig.~\ref{fig:examples} compares real and synthetic folds. The fold-quality floor
is cleared with minimum \MinTheta\ and median \MedTheta, recovery reaches at least \MinRec\
of the real rate, $w$ is reproduced to \WLo--\WHi\ of the real value, and the
re-measured scatter clears its floor with minimum \MinScat. The largest absolute
correlation between $\log P$ and a window property is \MaxRnoise, compared with
\MaxRnoiseReal\ in the real cohort.

The production draw also reproduces the confirmation measurements from Table~\ref{tab:calib}
to within \AgreeTheta\% in median $\theta_{\rm syn}/\theta_c$ and \AgreeRec\% in
$R_{\rm syn}/R_{\rm real}$, with \AgreeCross\ class changing sides of a floor. The
calibration and production paths therefore give the same operating point under
independent draws.

\begin{deluxetable}{lrrrrrr}[t]
\tabletypesize{\footnotesize}
\tablecaption{The delivered population, \PerClass\ per class.\label{tab:verify}}
\tablehead{\colhead{class} & \colhead{$P$} & \colhead{$A$} &
\colhead{S/N} & \colhead{$\theta$} & \colhead{$R$} & \colhead{IQR$_\theta$}}
\startdata
RR\,Lyr c/d & 0.32 & 0.302 & 50.0 & 1.103 & 1.000 & 1.49 \\
HADS & 0.11 & 0.244 & 36.8 & 1.108 & 1.000 & 0.40 \\
Cepheid & 5.22 & 0.434 & 212.4 & 1.028 & 1.030 & 0.14 \\
RR\,Lyr ab & 0.56 & 0.607 & 87.2 & 1.061 & 1.000 & 1.27 \\
EW & 0.34 & 0.209 & 49.4 & 1.039 & 1.000 & 0.86 \\
EB & 0.76 & 0.399 & 67.7 & 1.127 & 0.995 & 0.73 \\
EA & 2.27 & 0.137 & 31.2 & 1.003 & 0.986 & 1.10 \\
ROT & 5.43 & 0.008 & 2.3 & 1.157 & 0.914 & 0.94 \\
$\gamma$\,Cas & 3.23 & 0.003 & 3.3 & 1.299 & 0.917 & 0.90 \\
YSO & 5.81 & 0.092 & 2.7 & 1.186 & 0.941 & 1.03 \\
$\delta$\,Sct & 0.05 & 0.005 & 1.6 & 1.056 & 0.940 & 1.23 \\
\enddata
\tablecomments{$P$ (d), $A$ (mag) and S/N are medians of the drawn values.
The last three columns are ratios, synthetic over real; $\theta$ and $R$ have
floors at $1.00$ and $0.90$.}
\end{deluxetable}

{\addtolength{\tabcolsep}{9pt}
\begin{deluxetable*}{lrrrrrrrrr}[t!]
\tabletypesize{\footnotesize}
\tablecaption{Recovery of one period regressor, per class, on three sets:
the naive test split, the calibrated test split and the real hold-out curves
(up to 300 per class; $n$ is the real count). Left block: the model trained
on the naive set; right block: the model trained on the calibrated set.
Synthetic labels are exact; real ones are the refined catalogue period,
harmonic-aware, so the real column is the one a label error can only lower.
The last two columns are median $\bar\theta$ at the exact generated period on
the calibrated test curves and at the previously refined catalogue period on
the real hold-out. Unlike Table~\ref{tab:calib}, these columns use hold-out
subsets and no further grid minimisation; they are diagnostics, not floor
ratios.\label{tab:transfer}}
\tablehead{\colhead{class} & \colhead{$n$} &
\multicolumn{3}{c}{naive-trained model} & \multicolumn{3}{c}{calibrated-trained model} &
\multicolumn{2}{c}{$\bar\theta$ at truth} \\
\cline{3-5}\cline{6-8}\cline{9-10}
& & \colhead{naive} & \colhead{calib.} & \colhead{real} &
\colhead{naive} & \colhead{calib.} & \colhead{real} & \colhead{calib.} & \colhead{real}}
\startdata
RR\,Lyr c/d & 11 & 100 & 100 & 100 & 100 & 100 & 100 & 0.02 & 0.02 \\
HADS & 16 & 100 & 100 & 81 & 100 & 100 & 81 & 0.04 & 0.03 \\
Cepheid & 14 & 93 & 92 & 71 & 91 & 91 & 71 & 0.04 & 0.05 \\
RR\,Lyr ab & 28 & 100 & 100 & 100 & 100 & 100 & 100 & 0.05 & 0.06 \\
EW & 93 & 100 & 100 & 96 & 100 & 100 & 100 & 0.08 & 0.08 \\
EB & 25 & 100 & 100 & 96 & 100 & 100 & 96 & 0.11 & 0.16 \\
EA & 300 & 96 & 86 & 80 & 97 & 95 & 92 & 0.46 & 0.44 \\
ROT & 300 & 83 & 28 & 55 & 82 & 75 & 69 & 0.60 & 0.52 \\
$\gamma$\,Cas & 300 & 85 & 31 & 39 & 81 & 67 & 53 & 0.76 & 0.55 \\
YSO & 26 & 84 & 46 & 50 & 74 & 71 & 73 & 0.59 & 0.49 \\
$\delta$\,Sct & 300 & 79 & 19 & 49 & 79 & 76 & 62 & 0.78 & 0.75 \\
\hline
class median & & 96 & 92 & 80 & 97 & 95 & 81 & 0.11 & 0.16 \\
\enddata
\end{deluxetable*}
}

\subsection{Transfer to real photometry} \label{sec:transfer}

The difficulty floors are necessary conditions on the training set, not a guarantee
of transfer to real data. We therefore train the same period regressor on two
synthetic sets, one with the calibrated mechanisms and one with those mechanisms
switched off, and evaluate both on held-out real photometry. The task and model
are identical in the two runs, so the comparison isolates the effect of the
calibrated training distribution.

The real-data evaluation does not require a catalogue period as a label. For
each held-out light curve, both models predict a period, and the light curve is
folded at each prediction. We then compare the fold quality $\bar\theta$ at the
two predicted periods. If a model has learned the periodic structure in the
photometry rather than reproducing catalogue labels, its prediction should
produce a clean fold of the real light curve.

The task is period regression. The model is a small one-dimensional convolutional
network that operates on each light curve after binning it onto a uniform
4096-cell time grid, with robustly scaled magnitude and cell coverage as its two
input channels. It predicts one of 256 logarithmic period bins and then refines
the prediction with the same local fold search for every run. The calibrated
model is trained on \TrNtrain\ curves from the training split. The control uses the
same generator, templates, windows, periods and amplitudes, but with the six
calibrated knobs switched off. Thus the two training sets differ
only in the mechanisms used to impose the measured difficulty.

The test set contains \TrNreal\ real light curves from the held-out objects
$\mathcal{H}_{\rm out}$, with at most 300 objects per class. These objects are
excluded from the template pool, so the generator has not seen their
morphology. The two models are therefore evaluated on the same real photometry
with no overlap between the real test objects and the templates used for
training.

The comparison is paired on each real star. The two models predict a period for
the same light curve, which is then folded at each prediction and scored with
$\bar\theta$. The models agree on \TrSame\% of the stars. Among the \TrNdiff\ stars where
they disagree, the calibrated model gives the cleaner fold for \TrPairWin\%, with a
paired bootstrap 95\% interval of \TrPairLo--\TrPairHi\%. Across all \TrNreal\ stars, the median
$\bar\theta$ at the predicted period is \TrThCal\ for the calibrated model and
\TrThNaive\ for the naive model. This comparison uses only the real photometry and
the model predictions, so it does not depend on the catalogue period as a
label.

We can also measure the difficulty of the two training sets directly. Table~\ref{tab:transfer}
evaluates each model on the held-out split of both synthetic sets, where the
period labels are exact, and on the real hold-out curves. The model trained on
the naive set provides a common probe because it has not seen the calibrated
set or the real test curves. At the class median it recovers 96\% on the naive
set, 92\% on the calibrated set and 80\% on real photometry. The medians hide
where the calibration acts. For rotators, $\gamma$\,Cas and $\delta$\,Scuti the
probe recovers far less on the calibrated split than on the naive split (28\%
against 83\%, 31\% against 85\% and 19\% against 79\%), and less than on real
photometry (55\%, 39\% and 49\%). For this probe the calibrated set is therefore
harder than the naive set and than real photometry in the hardest classes.

The real column contains up to 300 objects per class and therefore has a
different class mix from either balanced synthetic split. Table~\ref{tab:transfer}
reports per-class rates and their class median rather than a pooled accuracy.

As a secondary check that depends on catalogue periods, pooled recovery within
10\% of the refined period or its half or double is 73\% for calibrated
training and 61\% for the control. The 12-point paired gain has a 95\% interval
of 10 to 14, with wins in six classes, ties in five and no losses. Catalogue
aliases make this corroborating evidence, and the label-free fold comparison
remains primary.

Together, these results show that the difficulty calibration produces a
training set harder than the naive set in the hardest classes, while its
difficulty relative to real photometry remains class dependent. This difference is
reflected in transfer to real light curves, where the calibrated model more
often produces the cleaner fold when the two models disagree. The floors thus
provide a practical condition for constructing the synthetic training
distribution, but they are not sufficient to guarantee transfer to other models
or tasks.

\section{Limitations} \label{sec:limits}

The difficulty floors constrain the difficulty of the synthetic photometry along
the measured axes, but they do not determine the mechanism that produces that
difficulty. A generator can therefore satisfy the floors while differing from
the real population in how its variability is distributed. The limitations
below illustrate this distinction and define the scope of what the calibrated
set is intended to represent.

\paragraph{RR Lyrae ab.}
RR Lyrae ab illustrates the distinction between matching difficulty and matching
the underlying variability. The generator reaches the required floors through
phase wander, but its residuals differ from the real class. On \RRabNsyn\ product curves,
the median residual has excess kurtosis \RRabKurt\ and
$\mathrm{sd}/(1.4826\,\mathrm{MAD})=\RRabSdmad$, compared with \RRabRealKurt\ and \RRabRealSdmad\ for \RRabNreal\
real RR Lyrae ab. With $\delta=0$, these values fall to \RRabNoDriftKurt\ and \RRabNoDriftSdmad. The
difference is also visible in a direct modulation measurement. Fitting an
amplitude scale and phase shift to each five-cycle chunk against the star's own
folded template, real RR Lyrae ab vary by \RRabModAmpRealMed\% in amplitude
(median rms; \RRabModAmpRealPn\% at the 90th percentile) and
\RRabModPhaRealMed\ cycles in phase (\RRabModPhaRealPn\ at the 90th
percentile), compared with \RRabModAmpSynMed\% (\RRabModAmpSynPn\%) and
\RRabModPhaSynMed\ (\RRabModPhaSynPn) in the synthetic curves. The overall
level is comparable, but the distribution is not: the synthetic population
lacks the real amplitude tail and concentrates too much variation in phase.
Thus the floors do what they are designed to do, but do not by themselves
require the synthetic variability to have the same structure as the real
stars.

\paragraph{Equal classes, unequal periods.}
Equal class counts also do not reproduce the period distribution of the real
cohort. Rotators and $\gamma$~Cas stars make up \PmargShare\% of the real sample, so
equal counts under-sample $P>\PmargLongP$~d by a factor of \PmargLong\ and over-sample
$P\approx\PmargShortP$~d by \PmargShort. The generator therefore matches the class counts while
changing the aggregate period distribution through the class weights, illustrating that the
difficulty floors do not by themselves determine the population distribution.

\paragraph{Unmodelled mechanisms.}
The generator does not explicitly model several sources of real variability,
including differential rotation \citep{reinhold2013,aigrain2015}, O'Connell
asymmetry \citep{oconnell1951}, eccentric secondaries, apsidal motion and
eclipse-timing variations \citep{borkovits2016}, blending in the $21''$ TESS
pixels \citep{ricker2015}, and finite-cadence smearing \citep{kipping2010}.
Each can increase the difficulty of period recovery, so their absence is
compatible with the floors only because other mechanisms supply the required
difficulty.

\paragraph{Competing periodicities.}
The treatment of multiperiodicity is not fully certified. $\delta$~Scuti curves
use $\beta=\BeatDsct$ and therefore include secondary modes, but Eq.~(\ref{eq:beat}) makes
these modes pure sinusoids while the labelled fundamental follows the warped
template $g$. The separation is weak because $\delta$~Scuti templates are
themselves nearly sinusoidal, with \PoolSinDsct\% of their Fourier power in the
fundamental, and the class's p90 asymmetry leaves \PoolSinDsctWarp\% after applying
$\psi$~(Eq.~\ref{eq:signal}). Thus only \PoolSinGap\% of the power distinguishes the labelled mode
from a secondary mode, below the noise in these curves. The synthetic curves
instead enforce $r_j<1$ in Eq.~(\ref{eq:beat}), making the labelled mode the strongest,
whereas real $\delta$~Scuti stars satisfy this only usually. HADS use
$\beta=\BeatHads$, so every synthetic curve has one period while real HADS can have
several \citep{breger2000}. For both classes, the measured $\theta$, $s$, and
$w$ at the labelled period and the peak outside $[0.4P,2.5P]$ do not certify
that the secondary periodicities are reproduced.

\paragraph{Scope of the sample.}
The generator inherits the scope and some of the limitations of the real
cohort. Its class labels come from \citet{gao2025}, whose reported purities
range from 83--99\% by class. A misclassified source therefore contributes its
template, period and amplitude to the wrong class pool, and no independent
crossmatch has been used here to bound this contamination. The delivered set
also uses two-minute cadence and one sector per star, so applications to other
cadences or multi-sector observations require the difficulty floors to be
re-measured and the generator recalibrated. Finally, the set spans the observed
distributions of period, amplitude and shape rather than a grid of physical
parameters. It is not a physical simulator and makes no claim about stars
outside the observed population.

\paragraph{Relation to other synthetic light-curve sets.}
Synthetic light curves have been used to train models when labels are scarce or
absent. PLAsTiCC \citep{kessler2019,hlozek2023} simulated survey light curves
from physical models, while \citet{martinezpalomera2022} generated periodic
variables conditioned on physical parameters and \citet{claytor2022} injected
simulated signals into real TESS photometry. Our construction differs in its
criterion for difficulty. Rather than judging realism from population
statistics or physical fidelity, we require each class to be at least as hard as
the real data along stated axes and verify the same requirement on the delivered
set.

\paragraph{The floors are necessary, not sufficient.} Whether a model trained
on the set transfers to real photometry depends on the model and the task.
\S\ref{sec:transfer} tests it for one model and one task, on real curves and
without a catalogue label; it does not certify other models.

\section{Summary}

Catalogue periods are not exact ground truth, and synthetic data that are easier
than the survey can teach shortcuts and overstate performance. We made the
one-sided requirement $D_{\rm syn}\geq D_{\rm real}$ operational for TESS,
class by class, using four measurable difficulty statistics, including
recoverability. We built a measurement-driven generator from real templates and
observing windows, calibrated its mechanisms against the real difficulty floors,
and delivered \Ncurves\ labelled light curves.

The calibration has consequences for transfer. A period regressor trained on
the calibrated set recovers \TrCalHit\% of real hold-out periods against \TrNaiveHit\% for the
naive control, while its predictions produce the cleaner fold on \TrPairWin\% of the
stars where the two models disagree. This comparison does not require a
catalogue period as a label. The calibrated set is also harder than the naive
set in the hardest classes; relative to real photometry, its recovery differs by class
and is lower for the hardest classes.

The floors are necessary, not sufficient. They constrain the difficulty of the
training distribution without uniquely determining its variability mechanisms,
and the generator remains limited by the population and observing conditions
represented in the real cohort. Finally, calibration and production must use
the same sampler. Otherwise individual mechanisms can compensate for sampling
differences while the aggregate statistics remain near their targets. The
difficulty floors therefore provide a measurable condition for constructing
synthetic training data, rather than a claim of complete physical realism.

\section{Future Work} \label{sec:future}

A natural next step is to make the pipeline domain agnostic, so that its
difficulty statistics, calibration procedure and synthetic-data generator can
be instantiated for a new survey or time-series domain without redesigning the
underlying framework. This requires separating the domain-specific components,
such as the definition of difficulty statistics, signal templates and noise
models, from the calibration and acceptance machinery. Applying the resulting
framework across surveys with different cadence, noise properties and sampling
patterns would test whether the one-sided difficulty criterion transfers beyond
the TESS setting. A further direction is to extend the calibration to additional
difficulty axes when the target domain exposes failure modes not captured by the
current statistics.

\paragraph{Data availability.} The TESS light curves are available from MAST
\citep{mast2021}. The generator code is available at
\url{https://github.com/AshishMahabal/TESSSyn} (release v1.0.0), the release
that produced this set. The delivered synthetic set of \Ncurves\ curves, with
the template and donor libraries, class priors, characterisation table and
calibration report it was painted from, is linked from the repository README.
That release paints new sets of any size from these files.

\facilities{TESS}

\software{NumPy \citep{harris2020}, SciPy \citep{virtanen2020}, scikit-learn
\citep{pedregosa2011} (including its Gaussian-process regressor), pandas
\citep{mckinney2010}, PyArrow, Matplotlib \citep{hunter2007}, h5py, PyTorch
\citep{paszke2019}, CUDA}

\clearpage
\appendix
\renewcommand{\theHequation}{\thesection.\arabic{equation}}
\counterwithin*{equation}{section}

\section{Settings and sample accounting} \label{app:params}

Table~\ref{tab:params} gives the per-class generator inputs.
Table~\ref{tab:flowcounts} follows the sample through each stage.
Table~\ref{tab:const} lists the remaining fixed settings, and its last column
records how each value was set. A value is measured from data or an injection
test, derived from another quantity, calibrated, or a design choice. A
threshold marked \emph{flat} changed signal retention by less than 0.04
percentage points over the tested range.

\begin{table*}[t!]
\centering
\caption{Per-class generator inputs beyond Tables~\ref{tab:classes}
and~\ref{tab:calib}.\label{tab:params}}
\footnotesize
\begin{tabular*}{\textwidth}{@{\extracolsep{\fill}}lrrrrrrrr@{}}
\hline\hline
class & KDE width & $\beta_c$ & $\varsigma_c$ &
$A_c^{(0.5)}$ & $A_c^{(99.5)}$ & $a_c$ &
$|\mathcal{G}_c|$ & $\med w_{\rm real}$ \\
\hline
RR\,Lyr c/d & 0.034 & $-0.55$ & 0.11 & 0.1452 & 0.755 & 0.190 & 95 & 0.020 \\
HADS & 0.067 & $-0.79$ & 0.19 & 0.0836 & 0.513 & 0.150 & 130 & 0.027 \\
Cepheid & 0.143 & $-0.39$ & 0.16 & 0.1652 & 0.820 & 0.165 & 133 & 0.005 \\
RR\,Lyr ab & 0.055 & $-0.27$ & 0.17 & 0.1413 & 1.121 & 0.155 & 245 & 0.012 \\
EW & 0.058 & $-0.38$ & 0.61 & 0.0019 & 1.175 & 0.005 & 789 & 0.020 \\
EB & 0.156 & $-0.39$ & 0.23 & 0.1200 & 1.460 & 0.005 & 200 & 0.015 \\
EA & 0.080 & $-0.75$ & 0.69 & 0.0015 & 1.969 & 0.020 & 2,645 & 0.032 \\
ROT & 0.090 & $-1.87$ & 0.50 & 0.0005 & 0.223 & 0.090 & 14,479 & 0.433 \\
$\gamma$\,Cas & 0.163 & $-2.47$ & 0.43 & 0.0004 & 0.068 & 0.045 & 7,737 & 0.299 \\
YSO & 0.246 & $-1.17$ & 0.64 & 0.0015 & 1.283 & 0.060 & 99 & 0.369 \\
$\delta$\,Sct & 0.057 & $-1.39$ & 0.33 & 0.0009 & 0.088 & 0.105 & 294 & 0.621 \\
\end{tabular*}
\par\smallskip
\begin{minipage}{0.98\textwidth}
\footnotesize\textit{Note.} KDE width is the kernel standard deviation in
$\log_{10}P$ (dex).  $\beta_c$ and $\varsigma_c$ are the intercept and scatter
of Eq.~\eqref{eq:ap}; $\alpha_c$ is in Table~\ref{tab:classes}.
$A_c^{(0.5)}$--$A_c^{(99.5)}$ is the amplitude support, $a_c$ the warp scale,
$|\mathcal{G}_c|$ the template-pool size, and $\med w_{\rm real}$ the donor
matching target.
\end{minipage}
\end{table*}

\begin{deluxetable*}{llll}[t!]
\tabletypesize{\footnotesize}
\tablewidth{\textwidth}
\tablecaption{Sample accounting through selection and
generation.\label{tab:flowcounts}}
\tablehead{\colhead{operation} & \colhead{population entering} &
\colhead{population retained} & \colhead{reserved, rejected or expanded}}
\startdata
\rcell{3.4cm}{Observed light-curve sample} &
\pcell{4.0cm}{\Ncohort\ objects; 1,092,226,800 measurements} &
\pcell{4.4cm}{\Ncohort\ objects} &
\pcell{4.8cm}{11 modelled classes plus 477 UV flare stars included before class selection} \\
\rcell{3.4cm}{Finite/error hygiene} &
\pcell{4.0cm}{\Ncohort\ objects} &
\pcell{4.4cm}{1,092,224,006 measurements} &
\pcell{4.8cm}{2,794 measurements rejected; no object removed} \\
\rcell{3.4cm}{Period refinement and routing} &
\pcell{4.0cm}{\BankNonUV\ periodic objects} &
\pcell{4.4cm}{64,866 foldable objects, including \NtmplCls\ template sources} &
\pcell{4.8cm}{3,952 non-foldable objects, of which \Npartial\ take the partial-window route;
\Nlowsnr\ low-S/N objects overall (54 foldable and one non-foldable)} \\
\rcell{3.4cm}{Class-prior estimation} &
\pcell{4.0cm}{\NtmplCls\ template sources} &
\pcell{4.4cm}{\Nprior\ objects in 11 classes} &
\pcell{4.8cm}{harmonic flags, $P>27$~d and prior-specific exclusions removed} \\
\rcell{3.4cm}{Object-level hold-out} &
\pcell{4.0cm}{67,534 eligible class members} &
\pcell{4.4cm}{6,753 held out; 60,781 available to fitted population components} &
\pcell{4.8cm}{hold-out objects excluded from templates and transfer training} \\
\rcell{3.4cm}{Donor-window selection} &
\pcell{4.0cm}{\Ncohort\ real windows} &
\pcell{4.4cm}{62,542 eligible donor windows; 985.9 million measurements} &
\pcell{4.8cm}{6,753 held-out windows excluded} \\
\rcell{3.4cm}{Joint calibration} &
\pcell{4.0cm}{11 classes; 3,767 tested parameter combinations} &
\pcell{4.4cm}{800 curves per cell; 24 cells $\times$ 4,000 confirmation curves per class} &
\pcell{4.8cm}{independent confirmation draw determines the selected combination} \\
\rcell{3.4cm}{Final synthetic sample} &
\pcell{4.0cm}{15,000 curves per class} &
\pcell{4.4cm}{\Ncurves\ curves; 2,608,357,570 measurements} &
\pcell{4.8cm}{131,816 train; 16,456 validation; 16,728 test, split by template} \\
\rcell{3.4cm}{Transfer experiment} &
\pcell{4.0cm}{\TrNtrain\ training curves per arm} &
\pcell{4.4cm}{\TrNreal\ held-out real curves} &
\pcell{4.8cm}{at most 300 real curves per class}
\enddata
\tablecomments{A single object may be eligible for more than one role, so
template and donor counts are parallel resources rather than additive
partitions.}
\end{deluxetable*}

{\renewcommand{\arraystretch}{0.95}
\begin{deluxetable*}{llll}[p]
\tabletypesize{\fontsize{7.67}{8.26}\selectfont}
\tablewidth{\textwidth}
\tablecaption{Fixed settings.\label{tab:const}}
\tablehead{\colhead{quantity} & \colhead{symbol} & \colhead{value} & \colhead{set by}}
\startdata
\cutinhead{Cleaning (\S\ref{sec:clean}, Appendix~\ref{app:clean})}
nomination threshold, with / without period & $k$ & $4.5$ / $6.0$ & design \\
variance explained to use the phase model & $G_{\min}$ & $0.2$ & flat \\
phase-error scale & $\delta\phi$ & $0.005$ & design \\
contiguity window; same-phase tolerance & $\Delta t$; $\Delta\phi$ & $0.02$~d; $0.004$ & design; flat \\
witnesses required & --- & $2$ & flat \\
phase-model nodes; bandwidths & $G$; $h$ & $512$; $\{0.004,0.010,0.025,0.06\}$ & design \\
bandwidth penalty; biweight scale; iterations & --- & $3/n_h$; $6\,{\rm MAD}$; $2$ & design \\
time-model bandwidth & --- & $0.15$~d & design \\
forced removal & --- & $\sigma_i>\max(4\med\sigma,Q_{99}\sigma)$, $F_i\leq0$ & design \\
\cutinhead{Fold quality and period recoverability (\S\ref{sec:diff})}
phase bins; bin origins & $n_b$; $J$ & $15$; $96$ & measured (App.~\ref{app:theta}); derived \\
local grid for $\thc$ & $j$, $\Delta f$ & $|j|\leq40$, $1/(5T)$ & design \\
recovery grid & $f$, $\Delta f$ & $[1/2.5P,1/0.4P]$, $1/(4T)$ & derived (App.~\ref{app:grid}) \\
harmonic set; tolerance; bar & $\mathcal{H}$; ---; --- & $\{\tfrac13,\tfrac12,1,2,3\}$; $0.10$; $0.9\,\Rreal$ & design \\
real curves per class for $\Rreal$ & --- & $\leq1200$ & design \\
\cutinhead{Amplitude and noise (\S\ref{sec:diff}, Appendix~\ref{app:amp})}
bin-count ladder; minimum per bin & $K_k$; --- & $25\times2^{0..7}$; $5$ & design \\
noise-floor constant; median efficiency & $c$; $\gamma$ & $3.0$; $\sqrt{\pi/2}$ & measured (null); derived \\
detection gate & --- & $A\sqrt{n_{k^\star}}/(\gamma\sigma_{k^\star})\geq3$ & design \\
difference order; gap tolerance & $k$; --- & $2$; $|\delta t-\med\delta t|\leq0.25\med\delta t$ & derived (Eq.~\ref{eq:sex}) \\
\cutinhead{Templates (\S\ref{sec:templates}, Appendix~\ref{app:tmpl})}
scatter bins & $K_\sigma$ & ${\rm clip}(\lfloor N/100\rfloor,40,200)$ & measured \\
Fourier orders; ridge & $\mathcal{O}$; $\lambda$ & $\{2,4,6,8,12,16\}$; $10^{-4}$ & design \\
CV folds & $K$ & $5$ contiguous time blocks & design \\
GP length scale; signal variance & $\ell$; $\sigma_f^2/\sreal^2$ & $[5\times10^{-3},5]$; $[10^{-3},10^{3}]$ & design \\
GP cells (fit / predict); optimiser restarts & $B$ & $200$ / $600$; $2$ & measured (App.~\ref{app:tmpl}) \\
fallback & --- & 40-bin median if $\chi^2_{\rm red}>5$ or coverage $<0.8$ & design \\
shape grid; normaliser & --- & $200$ points; $Q_{99.5}-Q_{0.5}$ & measured (\S\ref{sec:templates}) \\
\cutinhead{Generator (\S\ref{sec:gen})}
KDE bandwidth; support pad; period range & --- & Scott $\times1.3$; $0.2$~dex; $[0.02,27]$~d & design \\
amplitude support & --- & class $p_{0.5}$--$p_{99.5}$, redrawn & measured \\
template depth gate & --- & $(\max T-\min T)/2\sreal\geq2$ & design \\
donor candidates & --- & $25$ nearest in $\sigma_{\rm w}$ & design \\
warp clip & $|\kappa|$ & $\leq0.4$ & design \\
envelope process & $z$ & 4 sinusoids, $k_j\sim\mathcal{U}(0.5,2.5)$ per window & design \\
second modes & $n$; $\Delta_j$; $r_j/\beta$ & $2$--$3$; $\mathcal{U}(0.05,0.40)$; $\mathcal{U}(0.45,0.95)$ & design \\
outlier amplitude & $o$ & $\pm\,\mathcal{U}(4,8)\sqrt{\sigma_i^2+\sigma_{\rm ex}^2}$ & design \\
OU block length & --- & $\leq500$ nepers of decay & derived (App.~\ref{app:ar1}) \\
\cutinhead{Calibration and product (\S\ref{sec:select}, \S\ref{sec:verify})}
curves per cell; margin & $n_{\rm cal}$; $\mu$ & $800$; $0.02$ & design; measured (\S\ref{sec:select}) \\
confirmation & $K$; $n_{\rm conf}$ & $24$ cells; $4000$ curves, independent draw & design \\
overshoot band & --- & $\min\mathcal{L}_2+2\ln^2(1.15)$ & design \\
knob grids & $\eta$ & $0,.05,.10,.15,.20,.30,.45,.60,.80,1.0,1.3$ & design \\
 & $\rho$ & $0,.02,.05,.10,.15,.25,.40,.60,.85$ & design \\
 & $\delta$ & $0,.01,.03,.06,.12,.20$ & design \\
 & $\beta$ & $0,.35,.70,1.0$ (two-mode classes) & design \\
 & $\tau/T$; $h$ & $.003,.008,.02,.05,.15$; $0,.4,.8,1.2,1.6,2.0$ & design \\
curves per class; split & --- & $15{,}000$; 80/10/10 by template & design \\
\enddata
\end{deluxetable*}
}

\section{Measurement definitions} \label{app:measurement}

\subsection{Cleaning} \label{app:clean}

The phase model is scored at the catalogue period by the fraction of trimmed
variance it explains,
\begin{equation}
G(P_{\rm cat})=1-\frac{s_{\rm tr}^2[m-M_{P_{\rm cat}}]}{s_{\rm tr}^2[m]},
\label{eq:gain}
\end{equation}
where $s_{\rm tr}$ is the 2\%-trimmed standard deviation \citep{hampel1974}.
The phase model is used when a catalogue period exists and
$G(P_{\rm cat})\geq G_{\min}=0.2$. Otherwise the cleaner uses the time model.
This keeps a weak or wrong catalogue fold from defining the outliers.

\paragraph{Phase model.} The phase model is a local-linear fit on 512 phase
nodes $\phi_g$. For each bandwidth $h\in\{0.004,0.010,0.025,0.06\}$ with
$hN\geq12$,
\begin{equation}
(\hat a,\hat b)=\arg\min_{a,b}\sum_i K_h(\Delta_i)\,\omega_i\left[m_i-a-b\,\Delta_i\right]^2,
\label{eq:llphase}
\end{equation}
where $\Delta_i=\phi_i-\phi_g$ and $M_h(\phi_g)=\hat a$. The kernel is the
tricube $K_h(\Delta)=(1-|\Delta/h|^3)^3_+$ on the phase circle, with the data
wrapped three times. The bandwidth is chosen at each node by
\begin{equation}
h^\star(g)=\arg\min_h\;\hat s_h(g)^2\left(1+\frac{3}{\max(n_h(g),4)}\right).
\end{equation}
Here $\hat s_h(g)=1.4826\,\med|m_i-M_h(\phi_i)|$ over $|\phi_i-\phi_g|<0.06$,
and $n_h(g)$ is the number of points inside the kernel. A sharp feature lowers
$\hat s_h$ and so selects a narrow $h$. A sparse window raises the penalty
through $n_h$. The fit is averaged over three adjacent nodes. It is then
reweighted twice with Tukey's biweight \citep{beaton1974},
$\omega_i=(1-u_i^2)^2$ with $u_i={\rm clip}(r_i/6\,{\rm MAD}(r),-1,1)$. In
Eq.~\eqref{eq:zclean}, $\hat s(\phi)$ is the local MAD of the final residual
and $M'$ is the finite-difference gradient on the nodes.

\paragraph{Time model.} The time model is a biweighted local-linear fit in $t$
with a bandwidth of $0.15$~d. On this branch $W_2$ is not used and $k=6$.

\paragraph{Nomination.} An error in phase on a steep feature becomes an error
in magnitude, so it enters the outlier scale. With $\delta\phi=0.005$ the
standardised residuals are
\begin{equation}
\begin{aligned}
z_i^{\rm phase}
 &=\frac{m_i-M_P(\phi_i)}
 {\sqrt{\hat s(\phi_i)^2+[M'_P(\phi_i)\delta\phi]^2+\sigma_i^2}},\\
z_i^{\rm time}
 &=\frac{m_i-M_t(t_i)}
 {\sqrt{\hat s(t_i)^2+\sigma_i^2}} .
\end{aligned}
\label{eq:zclean}
\end{equation}
The derivative term keeps a small phase error on an eclipse wall from
nominating a good measurement. A measurement is nominated when $|z_i|>k$.

\paragraph{Witnesses.} Let
$\mathcal{S}_i=\{j:\sgn z_j=\sgn z_i,\;|z_j|>|z_i|/2\}$ hold the measurements
that deviate in the same direction as $i$ and by at least half as much. Let
$c_j=\lfloor(t_j-t_0)/P_{\rm cat}\rfloor$ be the cycle number. The two
witnesses are
\begin{align}
W_1(i)&:\;\big|\{j\in\mathcal{S}_i\setminus\{i\}:\;|t_j-t_i|\leq\Delta t\}\big|\geq2,\nonumber\\
W_2(i)&:\;\big|\{j\in\mathcal{S}_i:\;\|\phi_j-\phi_i\|_\circ\leq\Delta\phi,\;c_j\neq c_i\}\big|\geq2,
\label{eq:witness}
\end{align}
with $\Delta t=0.02$~d and $\Delta\phi=0.004$. On the phase-model branch a
nominated measurement is removed unless both $W_1$ and $W_2$ hold. On the
time-model branch it is removed unless $W_1$ holds.

Two further rules remove a measurement whatever the witnesses say. The first
removes it when its flux is not finite or not positive. The second removes a
nominated measurement when $\sigma_i>\max(4\med\sigma,Q_{99}\sigma)$.

\subsection{Fold quality and the number of bins} \label{app:theta}

For a trial period $P$, let phase bin $k$ hold $n_k\geq2$ points with sample
variance $s_k^2$. The fold quality and its average over $J$ bin origins
$\varepsilon_j=j/(Jn_b)$ are
\begin{equation}
\theta(P)=
\frac{\sum_k(n_k-1)s_k^2}
{\left[\sum_k(n_k-1)\right]{\rm Var}(m)},\qquad
\bar\theta(P)=\frac{1}{J}\sum_{j=1}^{J}\theta_j(P).
\label{eq:theta}
\end{equation}
The same definition is used for period refinement and for the comparison of
real and synthetic curves. $\bar\theta$ is computed in one pass from cumulative
sub-bin sums of centred magnitudes. It matches direct averaging over origins
to machine precision.

$\theta$ decreases monotonically with $n_b$ towards $\sigma^2/{\rm Var}(m)$.
The number of bins is therefore limited by how stably each bin's variance is
estimated. On $31{,}200$ matched refinements with origins averaged, the
recovered fraction is $69.7$, $69.2$, $67.1$, $65.8$, $64.8$ and $64.6$\% at
$n_b=10$, 12, 15, 20, 30 and 50. At $n_b=10$, averaging over origins raises
recovery from $50.0$ to $69.7\%$ overall and from $18.0$ to $53.4\%$ on
narrow-duty objects. We take $n_b=15$, which gives $1440/15=96$ origins. Its
recovery is 2.6 points below $n_b=10$. The benchmark curves share host light
curves, so its error is about 1 to 1.5 points.

\subsection{Amplitude} \label{app:amp}

A bin median of $n$ points has standard error $\gamma\sigma/\sqrt n$. For $K$
independent Gaussian bin medians, each extreme scales as $\sqrt{2\ln K}$. The
peak-to-peak range therefore suggests $c\approx2$. We use $c=3.0$, the
smallest value for which a flat star returns zero. The extra margin covers
correlation between adjacent bins and the maximum over eight scales. On a
white-noise host with a $0.20$~mag signal, the estimator returns $1.034$,
$1.046$ and $1.034$ of the true amplitude at duty $0.002$, at duty $0.2$ and
for a sinusoid. It returns $0.000$ on a null. Fig.~\ref{fig:est}a uses real
hosts rather than white noise, and its errors are larger.

The detection gate divides the amplitude by the standard error of one bin
median at the scale where the amplitude was measured. It requires
$A\sqrt{n_{k^\star}}/(\gamma\sigma_{k^\star})\geq3$. A 3~mmag $\delta$\,Scuti
signal under 2.5~mmag of noise per measurement is a strong detection once
$18{,}000$ measurements are folded. A gate of $A/\sigma>3$ per measurement
would exclude 18\% of the cohort. \Nlowsnr\ objects are excluded at this step,
either because they fail the gate or because no amplitude could be measured
(Table~\ref{tab:flowcounts}).

\subsection{Residual scatter and excess white noise} \label{app:sex}

The scatter used by the template fit and by the difficulty statistic is
measured before any template is chosen. Let $M_{K_\sigma}$ be the circular
interpolation of $K_\sigma$ medians in equal phase bins. Then
\begin{equation}
\begin{gathered}
r_i=m_i-M_{K_\sigma}(\phi_i),\qquad
K_\sigma={\rm clip}\!\left(\lfloor N/100\rfloor,40,200\right),\\
\sreal=1.4826\,\med_i\left|r_i-\med_j r_j\right|.
\end{gathered}
\label{eq:sigmareal}
\end{equation}
With about 100 points per bin, the reference follows the coherent fold without
counting its unresolved shape as noise. With
$\Delta^2m_i=m_{i+1}-2m_i+m_{i-1}$ over triples without a gap,
\begin{equation}
\sigma_{\rm ex}^2=\max\!\left(\left[\frac{1.4826\,\med_i|\Delta^2m_i|}{\sqrt6}\right]^2-\med_i(\sigma_i)^2,\;0\right).
\label{eq:sex}
\end{equation}
For white noise ${\rm Var}(\Delta^2\varepsilon)=6\sigma^2$, and the MAD is
scaled to a standard deviation \citep{rousseeuw1993}. With unequal errors,
subtracting $\med_i(\sigma_i)^2$ uses a typical error. It is not an exact
propagation for each triple.

\section{Generator processes} \label{app:forward}

\subsection{Envelope and phase wander} \label{app:z}

The amplitude envelope and the phase wander use independent draws of the same
slow process. For a donor window of duration $T_w$,
\begin{equation}
\begin{aligned}
\tilde z(t)=\sum_{j=1}^{4}q_j
 \sin\!\left(2\pi k_j\frac{t-t_0}{T_w}+\varphi_j\right),\\
z(t)=\frac{\tilde z(t)}
{\operatorname{sd}_{i}\!\left[\tilde z(t_i)\right]} ,
\end{aligned}
\label{eq:zprocess}
\end{equation}
where $q_j\sim\mathcal{N}(0,1)$, $k_j\sim\mathcal{U}(0.5,2.5)$ and
$\varphi_j\sim\mathcal{U}(0,2\pi)$. One draw enters the envelope in
Eq.~\eqref{eq:amod}. A second draw enters the phase in
Eq.~\eqref{eq:signal}. Normalising on the donor's own irregular times makes
$\eta$ and $\delta$ comparable across windows. The two draws are independent,
so amplitude modulation is not tied to timing wander.

\subsection{Correlated noise} \label{app:ar1}

Eq.~\eqref{eq:ou} is evaluated in segments of at most 500 e-folding times to
avoid underflow at the shortest $\tau$. Over 40 test settings with $\tau/T$
from 1 to $10^{-9}$, it matches a long-double recursion to $2\times10^{-13}$
and has the correct stationary variance.

\subsection{Amplitude sharing between modes} \label{app:beat}

With the fundamental at $A/2$ and $n$ incommensurate modes at $r_jA/2$, the
total variance is $(A/2)^2(1+\sum_jr_j^2)$. For $r_j\in[0.45,0.95]$ this is
about $1.5^2$ times the class value. $A$ is drawn from the observed $A|P$
relation, which already includes the extra modes. Eq.~\eqref{eq:beat}
therefore divides by this factor. On a noiseless sinusoidal template with two
or three modes, the undivided form inflates the total amplitude $1.65\times$
at $\beta=1$. With the division, $\theta$ rises from $0.015$ to $0.19$, $0.47$
and $0.65$ at $\beta=0.35$, $0.7$ and $1$. The total amplitude stays constant
to $0.3\%$.

\section{Period grids and template fitting} \label{app:computation}

\subsection{Resolution of the recovery grid} \label{app:grid}

The recovery search is
\begin{equation}
\begin{gathered}
f\in\left[\frac{1}{2.5P},\frac{1}{0.4P}\right],\qquad
\Delta f=\frac{1}{4T},\\
\hat P=\arg\min_f\bar\theta(1/f).
\end{gathered}
\label{eq:findgrid}
\end{equation}
The same grid and harmonic rule are applied to real and synthetic curves.

Folding at $P(1+\epsilon)$ moves the phase of a measurement at time $t$ by
$\epsilon t/P$ cycles. Over a window of length $T$ the fold therefore smears
by $\epsilon T/P$. Keeping the smear below $\kappa$ cycles requires
$|\delta P/P|\lesssim\kappa P/T$. A grid uniform in frequency with
$\Delta f=1/(\nu T)$ gives $\delta P/P=P/(\nu T)$. It meets the bound at any
$P$ with $\kappa=1/\nu$ \citep{vanderplas2018}. We use $\nu=4$, so
$\kappa=0.25$. At $T=27$~d the step is $4.6\times10^{-2}$ at $P=5$~d and
$1.6\times10^{-3}$ at $P=0.17$~d. A logarithmic grid of 400 points on
$[0.4P,2.5P]$ has a fixed step of $4.6\times10^{-3}$. On real contact binaries
it places the minimum at $1.5015P$ with $\theta=0.209$. The true minimum at
$0.5P$ has $\theta=0.028$. The logarithmic grid recovers a fraction $0.24$ of
these periods, against $1.00$ with Eq.~\eqref{eq:findgrid}.

\subsection{Template fitting} \label{app:tmpl}

\paragraph{Candidates.} For order $o\in\mathcal{O}=\{2,4,6,8,12,16\}$,
\begin{equation}
\begin{gathered}
T_o(\phi)=\mathbf{x}_o(\phi)^{\!\top}\hat{\boldsymbol\beta}_o,\qquad
\hat{\boldsymbol\beta}_o=
(X_o^{\!\top}X_o+\lambda I)^{-1}X_o^{\!\top}\mathbf{m},\\
\mathbf{x}_o(\phi)=
(1,\cos2\pi\phi,\sin2\pi\phi,\ldots,
\cos2\pi o\phi,\sin2\pi o\phi)^{\!\top},
\end{gathered}
\label{eq:fourier}
\end{equation}
with $\lambda=10^{-4}$. The GP candidate uses the kernel
\begin{equation}
k(\phi,\phi')=\sigma_f^2
\exp\!\left[-\frac{2\sin^2\!\pi(\phi-\phi')}{\ell^2}\right],
\label{eq:kernel}
\end{equation}
with the period fixed at one cycle, $\ell\in[5\times10^{-3},5]$ and
$\sigma_f^2/\sreal^2\in[10^{-3},10^3]$.

\paragraph{GP on phase cells.} Phase cell $c$ holds $n_c$ standardised
measurements with mean $\bar y_c$ and centroid $\bar\phi_c$. If the points in
a narrow cell share that centroid, then
$\sum_{i\in c}(y_i-f)^2=n_c(\bar y_c-f)^2+\sum_{i\in c}(y_i-\bar y_c)^2$
holds exactly. The likelihood then depends on a cell only through its mean and
its count. Replacing each phase by the cell centroid is the only
approximation, and it moves an input by at most $1/(2B)$. The posterior mean is
\begin{equation}
\begin{gathered}
\hat f(\phi)=\mathbf{k}_{\phi}^{\!\top}(K+D)^{-1}\bar{\mathbf y},\\
K_{cc'}=k(\bar\phi_c,\bar\phi_{c'}),\qquad
D={\rm diag}(1/n_c).
\end{gathered}
\label{eq:gpmean}
\end{equation}
The hyperparameters are fitted on $B=200$ cells with two deterministic
restarts. The posterior is then evaluated on $B=600$ cells. The fitted
$(\sigma_f,\ell)$ change by less than $0.1\%$ as $B$ ranges from 150 to 1200.
The kernel has no white-noise term. Measurement noise sits in $D$, and the
kernel models coherent signal only. Of the \GPlenN\ full-curve GP fits, one
per template source, \GPlenHi\ end at
$\ell=5$, where the kernel is flat to 8\% across the cycle. \GPlenLo\ end at
$\ell=5\times10^{-3}$.

\paragraph{Blocked score.} For a candidate $T$ fitted without the contiguous
time block $\mathcal{B}_k$,
\begin{equation}
{\rm CV}(T)=\frac{1}{N\sreal^2}
\sum_{k=1}^{5}\sum_{i\in\mathcal{B}_k}
\left[m_i-T^{(-k)}(\phi_i)\right]^2 .
\label{eq:cv}
\end{equation}
Product-to-sum identities reduce the normal equations of each Fourier order to
four trigonometric sums \citep{press1989,press2007}. These sums are
accumulated per block, so each fold's training system is the sum over the
other blocks. All six orders and five folds are scored in one pass, in
$\mathcal{O}(N\,o_{\max})$ time and $\mathcal{O}(o_{\max})$ memory. The GP is
scored on the same held-out measurements.

\paragraph{Period precision.} Refolding 150 accepted templates at a fractional
period error $\delta P/P$ changes them as follows.
\begin{center}
\begin{tabular}{lcc}
\hline
$\delta P/P$ & median template change & 90th percentile \\
\hline
$10^{-5}$ & 0.0\% & 0.1\% \\
$10^{-4}$ & 0.1\% & 1.1\% \\
$10^{-3}$ & 0.7\% & 10.3\% \\
$3\times10^{-3}$ & 2.0\% & 20.9\% \\
\hline
\end{tabular}
\end{center}
At $\delta P/P=10^{-4}$ the change is $2.0\%$ for a contact binary with about
90 cycles per sector, and $0.1\%$ for a rotator with about 3 cycles.

\begin{figure*}[t!]
\centering
\includegraphics[width=0.95\textwidth]{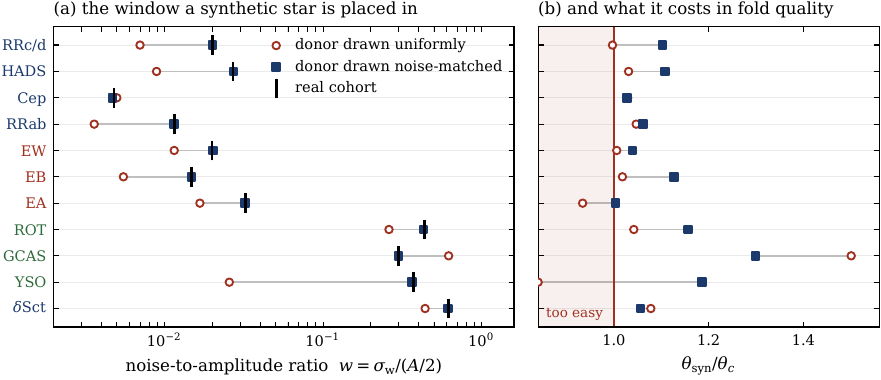}
\caption{The donor factor of Table~\ref{tab:inv}. (a) Noise-to-amplitude $w$
(Eq.~\ref{eq:sw}) per class for the real cohort (black bar), the product with
a uniform donor (open red) and the product with the matched donor (blue).
(b) The resulting fold quality relative to the real class. Both products use
the adopted knobs, and only the donor draw differs. With a uniform donor,
\UnifNtheta\ classes fall below the floor (shaded) and $\gamma$\,Cas reaches
$\UnifGCAStheta\times$. The red-noise term then supplies the difficulty that
the photometry should supply. $\theta$ stays near its target through the
wrong mechanism.}
\label{fig:donor}
\end{figure*}

\section{Calibration rule and donor sensitivity} \label{app:caldetails}

\subsection{The selection rule in full} \label{app:select}

The rule is lexicographic. It applies four steps in order.
\begin{enumerate}\itemsep1pt
\item Discard cells with $\Rsyn<0.9(1+\mu)\,\Rreal$. If none remain, keep all
  and report the class as recovery-bound.
\item Keep the cells that minimise $\mathcal{L}_1$ (Eq.~\ref{eq:L1}).
\item Keep those with $\mathcal{L}_2\leq\mathcal{L}_2^{\min}+2\ln^2(1.15)$.
\item Minimise $\mathcal{L}_3$, then $\mathcal{L}_4$.
\end{enumerate}
The quantity $2\ln^2(1.15)=\BandBudget$ is the width of a band measured from
each class minimum. It is not a threshold on its own. This matters for
\BandEmptyCls, whose minimum attainable $\mathcal{L}_2$ values are
\BandEmptyVals. Excess spread is penalised because a distribution much wider
than the real one adds curves easier than any real member. On the adopted
grids the penalty changes \PenaltyBinds\ pick, so it acts as a guard. The
spread ranks below the medians because $\mathcal{L}_1$ has no overshoot term.
If $\mathcal{L}_3$ were added to it, the search could buy spread at any cost
once the spread floor is out of reach. On the Cepheid search draw the summed rule
picks $\theta$ at $\CephSumTheta\times$ the floor and scatter at
$\CephSumScat\times$, with recovered fraction $\CephSumRec$. The adopted rule
gives $\CephAdTheta\times$ and $\CephAdRec$. A symmetric loss
$d_\theta^2+d_s^2$ would score $0.91\times$ and $1.10\times$ as equally good.

\subsection{Search schedule} \label{app:search}

Each class is searched in six stages. Every stage paints 800 curves per cell
and ranks the cells by Eqs.~\eqref{eq:L1}, \eqref{eq:L2} and \eqref{eq:L34}.
Each stage starts from the best cell found so far.
\begin{enumerate}\itemsep1pt
\item Every second grid value of $\eta$, $\rho$, $\delta$ and $\beta$, plus the
  last, with $\tau/T=0.15$ and $h=0$.
\item One grid step either side of the best cell in $\eta$, $\rho$, $\delta$
  and $\beta$.
\item The full $\rho$ grid crossed with the full $\tau$ grid.
\item One step either side in $\eta$, $\rho$, $\delta$, $\beta$ and $\tau$.
\item The full $\delta$ grid crossed with the full $h$ grid.
\item One step either side in $\eta$, $\rho$ and $h$.
\end{enumerate}
The 24 leading cells over all six stages are then repainted on an independent
draw of 4000 curves. The same ranking on that draw alone picks
$\mathbf{k}^\star$.

\subsection{Sensitivity to the donor factor} \label{app:donor}

Fig.~\ref{fig:donor} shows the donor row of Table~\ref{tab:inv} for each
class. Windows drawn uniformly for YSOs are \UnifYSOquiet\ times quieter than
the windows real YSOs occupy.


\begin{thebibliography}{}

\bibitem[Aguirre et al.(2019)]{aguirre2019} Aguirre, C., Pichara, K., \&
Becker, I.\ 2019, \mnras, 482, 5078

\bibitem[Aigrain \& Foreman-Mackey(2023)]{aigrain2023} Aigrain, S., \&
Foreman-Mackey, D.\ 2023, \araa, 61, 329

\bibitem[Aigrain et al.(2015)]{aigrain2015} Aigrain, S., Llama, J., Ceillier,
T., et al.\ 2015, \mnras, 450, 3211

\bibitem[Antoci et al.(2019)]{antoci2019} Antoci, V., Cunha, M.~S., Bowman,
D.~M., et al.\ 2019, \mnras, 490, 4040

\bibitem[Audenaert et al.(2021)]{audenaert2021} Audenaert, J., Kuszlewicz,
J.~S., Handberg, R., et al.\ 2021, \aj, 162, 209

\bibitem[Beaton \& Tukey(1974)]{beaton1974} Beaton, A.~E., \& Tukey, J.~W.\
1974, Technometrics, 16, 147

\bibitem[Becker et al.(2020)]{becker2020} Becker, I., Pichara, K., Catelan,
M., et al.\ 2020, \mnras, 493, 2981

\bibitem[Ben-David et al.(2010)]{bendavid2010} Ben-David, S., Blitzer, J.,
Crammer, K., et al.\ 2010, Machine Learning, 79, 151

\bibitem[Benk\H{o} et al.(2010)]{benko2010} Benk\H{o}, J.~M., Kolenberg, K.,
Szab\'o, R., et al.\ 2010, \mnras, 409, 1585

\bibitem[Bergmeir \& Ben\'itez(2012)]{bergmeir2012} Bergmeir, C., \&
Ben\'itez, J.~M.\ 2012, Information Sciences, 191, 192

\bibitem[Bla\v{z}ko(1907)]{blazhko1907} Bla\v{z}ko, S.\ 1907, Astronomische
Nachrichten, 175, 325

\bibitem[Borkovits et al.(2016)]{borkovits2016} Borkovits, T., Hajdu, T.,
Sztakovics, J., et al.\ 2016, \mnras, 455, 4136

\bibitem[Bowman et al.(2019)]{bowman2019} Bowman, D.~M., Burssens, S.,
Pedersen, M.~G., et al.\ 2019, Nature Astronomy, 3, 760

\bibitem[Bowman et al.(2020)]{bowman2020} Bowman, D.~M., Burssens, S.,
Sim\'on-D\'iaz, S., et al.\ 2020, \aap, 640, A36

\bibitem[Breger(2000)]{breger2000} Breger, M.\ 2000, in ASP Conf.\ Ser.\ 210,
Delta Scuti and Related Stars, ed.\ M.~Breger \& M.~Montgomery (San Francisco,
CA: ASP), 3

\bibitem[Burman et al.(1994)]{burman1994} Burman, P., Chow, E., \& Nolan, D.\
1994, Biometrika, 81, 351

\bibitem[Cawley \& Talbot(2010)]{cawley2010} Cawley, G.~C., \& Talbot, N.~L.~C.\
2010, Journal of Machine Learning Research, 11, 2079

\bibitem[Chen et al.(2020)]{chen2020} Chen, X., Wang, S., Deng, L., et al.\
2020, \apjs, 249, 18

\bibitem[Claytor et al.(2022)]{claytor2022} Claytor, Z.~R., van Saders, J.~L.,
Llama, J., et al.\ 2022, \apj, 927, 219

\bibitem[Cleveland(1979)]{cleveland1979} Cleveland, W.~S.\ 1979, Journal of
the American Statistical Association, 74, 829

\bibitem[Cody et al.(2014)]{cody2014} Cody, A.~M., Stauffer, J., Baglin, A.,
et al.\ 2014, \aj, 147, 82

\bibitem[Drake et al.(2014)]{drake2014} Drake, A.~J., Graham, M.~J.,
Djorgovski, S.~G., et al.\ 2014, \apjs, 213, 9

\bibitem[Efron(1979)]{efron1979} Efron, B.\ 1979, Annals of Statistics, 7, 1

\bibitem[Ehrgott(2005)]{ehrgott2005} Ehrgott, M.\ 2005, Multicriteria
Optimization (2nd ed.; Berlin: Springer)

\bibitem[Fan \& Gijbels(1996)]{fan1996} Fan, J., \& Gijbels, I.\ 1996, Local
Polynomial Modelling and Its Applications (London: Chapman \& Hall)

\bibitem[Foreman-Mackey et al.(2017)]{foremanmackey2017} Foreman-Mackey, D.,
Agol, E., Ambikasaran, S., \& Angus, R.\ 2017, \aj, 154, 220

\bibitem[Fr\'enay \& Verleysen(2014)]{frenay2014} Fr\'enay, B., \& Verleysen,
M.\ 2014, IEEE Transactions on Neural Networks and Learning Systems, 25, 845

\bibitem[Gao et al.(2025)]{gao2025} Gao, X., Chen, X., Wang, S., \& Liu, J.\
2025, \apjs, 276, 57

\bibitem[Geirhos et al.(2020)]{geirhos2020} Geirhos, R., Jacobsen, J.-H.,
Michaelis, C., et al.\ 2020, Nature Machine Intelligence, 2, 665

\bibitem[Graham et al.(2013)]{graham2013} Graham, M.~J., Drake, A.~J.,
Djorgovski, S.~G., Mahabal, A.~A., \& Donalek, C.\ 2013, \mnras, 434, 3423

\bibitem[Hampel(1974)]{hampel1974} Hampel, F.~R.\ 1974, Journal of the
American Statistical Association, 69, 383

\bibitem[Harris et al.(2020)]{harris2020} Harris, C.~R., Millman, K.~J., van der
Walt, S.~J., et al.\ 2020, Nature, 585, 357

\bibitem[Hlo\v{z}ek et al.(2023)]{hlozek2023} Hlo\v{z}ek, R., Malz, A.~I.,
Ponder, K.~A., et al.\ 2023, \apjs, 267, 25

\bibitem[Hoerl \& Kennard(1970)]{hoerl1970} Hoerl, A.~E., \& Kennard, R.~W.\
1970, Technometrics, 12, 55

\bibitem[Hon et al.(2018)]{hon2018} Hon, M., Stello, D., \& Yu, J.\ 2018,
\mnras, 476, 3233

\bibitem[Hunter(2007)]{hunter2007} Hunter, J.~D.\ 2007, Computing in Science
\& Engineering, 9, 90

\bibitem[Ivezi\'c et al.(2014)]{ivezic2014} Ivezi\'c, \v{Z}., Connolly, A.~J.,
VanderPlas, J.~T., \& Gray, A.\ 2014, Statistics, Data Mining, and Machine
Learning in Astronomy (Princeton, NJ: Princeton Univ.\ Press)

\bibitem[Jamal \& Bloom(2020)]{jamal2020} Jamal, S., \& Bloom, J.~S.\ 2020,
\apjs, 250, 30

\bibitem[Jenkins et al.(2016)]{jenkins2016} Jenkins, J.~M., Twicken, J.~D.,
McCauliff, S., et al.\ 2016, \procspie, 9913, 99133E

\bibitem[Kelly et al.(2009)]{kelly2009} Kelly, B.~C., Bechtold, J., \&
Siemiginowska, A.\ 2009, \apj, 698, 895

\bibitem[Kelly et al.(2014)]{kelly2014} Kelly, B.~C., Becker, A.~C.,
Sobolewska, M., Siemiginowska, A., \& Uttley, P.\ 2014, \apj, 788, 33

\bibitem[Kessler et al.(2019)]{kessler2019} Kessler, R., Narayan, G.,
Avelino, A., et al.\ 2019, \pasp, 131, 094501

\bibitem[Kim \& Bailer-Jones(2016)]{kim2016} Kim, D.-W., \& Bailer-Jones,
C.~A.~L.\ 2016, \aap, 587, A18

\bibitem[Kipping(2010)]{kipping2010} Kipping, D.~M.\ 2010, \mnras, 408, 1758

\bibitem[Leadbetter et al.(1983)]{leadbetter1983} Leadbetter, M.~R., Lindgren,
G., \& Rootz\'en, H.\ 1983, Extremes and Related Properties of Random Sequences
and Processes (New York: Springer)

\bibitem[Long et al.(2012)]{long2012} Long, J.~P., El Karoui, N., Rice, J.~A.,
Richards, J.~W., \& Bloom, J.~S.\ 2012, \pasp, 124, 280

\bibitem[MacKay(1998)]{mackay1998} MacKay, D.~J.~C.\ 1998, in Neural Networks
and Machine Learning, ed.\ C.~M.~Bishop, NATO ASI Series F, 168 (Berlin:
Springer), 133

\bibitem[Mahabal et al.(2019)]{mahabal2019} Mahabal, A., Rebbapragada, U.,
Walters, R., et al.\ 2019, \pasp, 131, 038002

\bibitem[Mart\'inez-Palomera et al.(2022)]{martinezpalomera2022}
Mart\'inez-Palomera, J., Bloom, J.~S., \& Abrahams, E.~S.\ 2022, \aj, 164, 263

\bibitem[MAST(2021)]{mast2021} MAST Team 2021, TESS Light Curves -- All
Sectors (STScI/MAST), doi:10.17909/t9-nmc8-f686

\bibitem[McKinney(2010)]{mckinney2010} McKinney, W.\ 2010, in Proc. 9th Python
in Science Conference, 56, doi:10.25080/Majora-92bf1922-00a

\bibitem[McQuillan et al.(2014)]{mcquillan2014} McQuillan, A., Mazeh, T., \&
Aigrain, S.\ 2014, \apjs, 211, 24

\bibitem[Naul et al.(2018)]{naul2018} Naul, B., Bloom, J.~S., P\'erez, F., \&
van der Walt, S.\ 2018, Nature Astronomy, 2, 151

\bibitem[Northcutt et al.(2021)]{northcutt2021} Northcutt, C.~G., Jiang, L.,
\& Chuang, I.~L.\ 2021, Journal of Artificial Intelligence Research, 70, 1373

\bibitem[O'Connell(1951)]{oconnell1951} O'Connell, D.~J.~K.\ 1951,
Publications of the Riverview College Observatory, 2, 85

\bibitem[Paszke et al.(2019)]{paszke2019} Paszke, A., Gross, S., Massa, F., et
al.\ 2019, in Advances in Neural Information Processing Systems 32, 8024

\bibitem[Pearson et al.(2018)]{pearson2018} Pearson, K.~A., Palafox, L., \&
Griffith, C.~A.\ 2018, \mnras, 474, 478

\bibitem[Pedregosa et al.(2011)]{pedregosa2011} Pedregosa, F., Varoquaux, G.,
Gramfort, A., et al.\ 2011, Journal of Machine Learning Research, 12, 2825

\bibitem[Pont et al.(2006)]{pont2006} Pont, F., Zucker, S., \& Queloz, D.\
2006, \mnras, 373, 231

\bibitem[Press \& Rybicki(1989)]{press1989} Press, W.~H., \& Rybicki, G.~B.\
1989, \apj, 338, 277

\bibitem[Press et al.(2007)]{press2007} Press, W.~H., Teukolsky, S.~A.,
Vetterling, W.~T., \& Flannery, B.~P.\ 2007, Numerical Recipes (3rd ed.;
Cambridge: Cambridge Univ.\ Press)

\bibitem[Pr\v{s}a et al.(2011)]{prsa2011} Pr\v{s}a, A., Batalha, N., Slawson,
R.~W., et al.\ 2011, \aj, 141, 83

\bibitem[Pr\v{s}a et al.(2022)]{prsa2022} Pr\v{s}a, A., Kochoska, A., Conroy,
K.~E., et al.\ 2022, \apjs, 258, 16

\bibitem[Qui\~nonero-Candela et al.(2009)]{quinonero2009}
Qui\~nonero-Candela, J., Sugiyama, M., Schwaighofer, A., \& Lawrence, N.~D.,
eds.\ 2009, Dataset Shift in Machine Learning (Cambridge, MA: MIT Press)

\bibitem[Rasmussen \& Williams(2006)]{rasmussen2006} Rasmussen, C.~E., \&
Williams, C.~K.~I.\ 2006, Gaussian Processes for Machine Learning (Cambridge,
MA: MIT Press)

\bibitem[Reinhold et al.(2013)]{reinhold2013} Reinhold, T., Reiners, A., \&
Basri, G.\ 2013, \aap, 560, A4

\bibitem[Richards et al.(2011)]{richards2011} Richards, J.~W., Starr, D.~L.,
Butler, N.~R., et al.\ 2011, \apj, 733, 10

\bibitem[Ricker et al.(2015)]{ricker2015} Ricker, G.~R., Winn, J.~N.,
Vanderspek, R., et al.\ 2015, JATIS, 1, 014003

\bibitem[Rivinius et al.(2013)]{rivinius2013} Rivinius, T., Carciofi, A.~C.,
\& Martayan, C.\ 2013, \aapr, 21, 69

\bibitem[Roberts et al.(2017)]{roberts2017} Roberts, D.~R., Bahn, V., Ciuti,
S., et al.\ 2017, Ecography, 40, 913

\bibitem[Rousseeuw \& Croux(1993)]{rousseeuw1993} Rousseeuw, P.~J., \& Croux,
C.\ 1993, Journal of the American Statistical Association, 88, 1273

\bibitem[Schwarz(1978)]{schwarz1978} Schwarz, G.\ 1978, Annals of Statistics,
6, 461

\bibitem[Scott(1992)]{scott1992} Scott, D.~W.\ 1992, Multivariate Density
Estimation (New York: Wiley)

\bibitem[Shallue \& Vanderburg(2018)]{shallue2018} Shallue, C.~J., \&
Vanderburg, A.\ 2018, \aj, 155, 94

\bibitem[Shimodaira(2000)]{shimodaira2000} Shimodaira, H.\ 2000, Journal of
Statistical Planning and Inference, 90, 227

\bibitem[Simon \& Lee(1981)]{simon1981} Simon, N.~R., \& Lee, A.~S.\ 1981,
\apj, 248, 291

\bibitem[Smith et al.(2012)]{smith2012} Smith, J.~C., Stumpe, M.~C., Van
Cleve, J.~E., et al.\ 2012, \pasp, 124, 1000

\bibitem[Stellingwerf(1978)]{stellingwerf1978} Stellingwerf, R.~F.\ 1978, \apj,
224, 953

\bibitem[Stoehr et al.(2008)]{stoehr2008} Stoehr, F., White, R., Smith, M., et
al.\ 2008, in ASP Conf.\ Ser.\ 394, Astronomical Data Analysis Software and
Systems XVII, ed.\ R.~W.~Argyle, P.~S.~Bunclark, \& J.~R.~Lewis (San
Francisco, CA: ASP), 505

\bibitem[Stumpe et al.(2012)]{stumpe2012} Stumpe, M.~C., Smith, J.~C., Van
Cleve, J.~E., et al.\ 2012, \pasp, 124, 985

\bibitem[Stumpe et al.(2014)]{stumpe2014} Stumpe, M.~C., Smith, J.~C.,
Catanzarite, J.~H., et al.\ 2014, \pasp, 126, 100

\bibitem[Uhlenbeck \& Ornstein(1930)]{uhlenbeck1930} Uhlenbeck, G.~E., \&
Ornstein, L.~S.\ 1930, Physical Review, 36, 823

\bibitem[VanderPlas(2018)]{vanderplas2018} VanderPlas, J.~T.\ 2018, \apjs, 236,
16

\bibitem[Varma \& Simon(2006)]{varma2006} Varma, S., \& Simon, R.\ 2006, BMC
Bioinformatics, 7, 91

\bibitem[Virtanen et al.(2020)]{virtanen2020} Virtanen, P., Gommers, R.,
Oliphant, T.~E., et al.\ 2020, Nature Methods, 17, 261

\bibitem[von Neumann et al.(1941)]{vonneumann1941} von Neumann, J., Kent,
R.~H., Bellinson, H.~R., \& Hart, B.~I.\ 1941, Annals of Mathematical
Statistics, 12, 153

\end{thebibliography}
\end{document}